\documentclass{sbc2019}

\usepackage{graphicx}
\usepackage[utf8]{inputenc}
\usepackage[misc,geometry]{ifsym} 
\usepackage{fontawesome}
\usepackage{academicons}
\usepackage{xcolor}
\usepackage{hyperref} 
\usepackage{aas_macros}
\usepackage[bottom]{footmisc}
\providecommand{\affilfont}{}

\usepackage{amsthm, logicproof}
\usepackage{amsmath, amssymb}

\usepackage{pifont}
\newcommand{\cmark}{\ding{51}}
\newcommand{\xmark}{\ding{55}}

\usepackage[most]{tcolorbox} 

\definecolor{orcidlogo}{rgb}{0.37,0.48,0.13}
\definecolor{unilogo}{rgb}{0.16, 0.26, 0.58}
\definecolor{maillogo}{rgb}{0.58, 0.16, 0.26}
\definecolor{darkblue}{rgb}{0.0,0.0,0.0}
\hypersetup{colorlinks,breaklinks,
            linkcolor=darkblue,urlcolor=darkblue,
            anchorcolor=darkblue,citecolor=darkblue}

\jid{JSERD}
\jtitle{Journal of Software Engineering Research and Development, 2026, 14:1, pp. 675--693, }
\doi{10.5753/jserd.2026.7727}
\copyrightstatement{This work is licensed under a Creative Commons Attribution 4.0 International License}
\jyear{2026}

\title[A Causal Loop Diagram supporting tool to bridge System Thinking and Software Engineering]{A Causal Loop Diagram supporting tool to bridge System Thinking and Software Engineering}

\author[Lahass et al. 2026]{
    \affil{\textbf{Thiago Felippe Neitzke Lahass}~\href{https://orcid.org/0009-0006-2697-5385}{\textcolor{orcidlogo}{\aiOrcid}}~~[~\textbf{Federal University of Espírito Santo~}|\href{mailto:lahassthiagofelippe@gmail.com}{~\textbf{\textit{lahassthiagofelippe@gmail.com}}}]}

    \affil{\textbf{Júlia de Souza Borges}~\href{https://orcid.org/0009-0003-9093-4500}{\textcolor{orcidlogo}{\aiOrcid}}~~[~\textbf{Federal University of Espírito Santo~}|\href{mailto:juliadsouzaborges@gmail.com}{~\textbf{\textit{juliadsouzaborges@gmail.com}}}]}

    \affil{\textbf{Amanda B. Apolinário}~\href{https://orcid.org/0009-0000-3411-7360}{\textcolor{orcidlogo}{\aiOrcid}}~~[~\textbf{Federal University of Espírito Santo~}|\href{mailto:amandabrito84@gmail.com}{~\textbf{\textit{amandabrito84@gmail.com}}}]}

    \affil{\textbf{Paulo Sérgio dos Santos Júnior}~\href{https://orcid.org/0000-0003-4354-9418}{\textcolor{orcidlogo}{\aiOrcid}}~~[~\textbf{Federal Institute of Education, Science and Technology of Espírito Santo~}|\href{mailto:paulo.junior@ifes.edu.br}{~\textbf{\textit{paulo.junior@ifes.edu.br}}}]}

    \affil{\textbf{Monalessa P. Barcellos}~\href{https://orcid.org/0000-0002-6225-9478}{\textcolor{orcidlogo}{\aiOrcid}}~~[~\textbf{Federal University of Espírito Santo~}|\href{mailto:monalessa@inf.ufes.br}{~\textbf{\textit{monalessa@inf.ufes.br}}}]}
}

\begin{document}

\begin{frontmatter}
\maketitle

\begin{abstract}
\textbf{Abstract}

Software organizations operate in complex socio-technical environments that involve processes, people, culture, and other factors that affect their behavior. In such environments, it is crucial to understand their elements and interconnections. System Thinking (ST) offers several tools to provide a comprehensive understanding of organizations, enabling process/product improvement and problem-solving. The Causal Loop Diagram (CLD) is one of these tools and its use stands out. CLD represents feedback-driven behaviors in complex systems and enables the visualization of organizational dynamics and the identification of systemic patterns. By understanding how the organization behaves, it is possible to identify problems and define actions aimed at improving products and processes. Currently, CLDs are typically created with generic diagramming tools that treat diagrams as drawings. These tools provide limited or no support for identifying feedback structures or behavior patterns, placing the responsibility for consistency checking and pattern recognition on modelers and making the activity error-prone and time-consuming. To help address this gap, we developed CaLMo  (\textit{\underline{Ca}usal \underline{L}oop Diagram \underline{Mo}deler}), a web-based tool to support software engineers to create and analyze CLDs. CaLMo treats CLDs as structured models, ensures conformance with basic modeling rules, and, automatically identifies reinforcing and balancing feedback loops from variables and causal links and detects instances of eight core archetypes that represent behavior patterns. This paper presents CaLMo (requirements, structural model, architecture, and main features), illustrates its use, and reports a study performed with professionals from a software organization, who found the tool easy to use and helpful to structure CLDs, reduce modeling errors, and understand feedback structures and archetypes. The results provide initial indications that CaLMo may support the understanding of organizational behaviors and suggest potential to lower the entry barrier for applying ST tools to software engineering problems.
\end{abstract}

\begin{keywords}
Causal Loop Diagram, System Thinking, Software Engineering, Modeling Tool
\end{keywords}

\end{frontmatter}

\section{Introduction}
\label{sec:intro}
The digital transformation of society has reshaped the software development landscape and imposed new challenges to software organizations. Teams are increasingly expected to deliver faster, accommodate frequent changes in requirements, operate with low tolerance to failures, and continuously adapt to evolving business models \citep{Barcellos2020}. Dealing with these demands is not merely a matter of improving isolated practices or technologies. It involves coordinated changes in processes, people, tools, and culture. In such a setting, local optimizations often fail to address systemic problems, and a broader understanding of organizational dynamics becomes necessary. System Thinking (ST) has been pointed out as a suitable approach to support this systemic perspective \citep{sbes_Unveiling_Julia}.

ST views an organization as a system\footnote{Thus, in this paper, when talking about systems in the ST context, we refer to organizational environments (or extracts of them).}, composed of interconnected elements (e.g., teams, artifacts, and practices) whose interactions give rise to characteristic patterns of behavior over time \citep{meadows2008thinking, sterman2000business}. Rather than asking only \textit{what is happening?}, ST is concerned with \textit{why does it keep happening?} and \textit{how does structural feedback sustain or counteract these behaviors?}. To reason about these aspects, ST relies on diagramming techniques and tools that support system modeling, such as Causal Loop Diagram (CLD) and Stock-and-Flow Diagram \citep{fakhimibasic}. In this paper, we refer to them as \textit{ST modeling tools}.

In a prior study, we conducted a systematic literature mapping to investigate how ST modeling tools have been used in Software Engineering (SE) \citep{sbes_Unveiling_Julia}. The results revealed that CLD has been the predominant modeling tool in this context, mainly because it offers a lightweight yet expressive way of representing causal relations and feedback loops that affect software processes and products. At the same time, the study revealed that the adoption of ST in SE is still limited: most reported uses are punctual, exploratory, or conducted by researchers with prior experience in ST. Although the literature reports promising benefits, such as providing a holistic view of organizations \citep{fatema2017analyse, fatema2017factors}, supporting reasoning about systemic side effects \citep{sbes_Unveiling_Julia}, and identifying candidate interventions to address recurring problems \citep{ching2018evaluating, santos2020going}, the use of ST modeling tools in SE remains incipient. Among the reported barriers are the need for specific expertise to build and interpret CLDs, the perceived steep learning curve for practitioners, and the lack of automated support to guide modeling and validate the resulting diagrams  \citep{sbes_Unveiling_Julia}.

In our investigation \citep{sbes_Unveiling_Julia}, we did not identify any tools specifically designed to support CLD modeling and analysis. The analyzed studies typically employed general-purpose diagramming or presentation tools (e.g., Visual Paradigm\footnote{ \url{https://www.visual-paradigm.com/}} and draw.io\footnote{ \url{https://www.drawio.com/}}), or generic online diagramming and whiteboard tools that offer CLD templates and shapes (e.g., Miro\footnote{ \url{https://miro.com/}}, Creately\footnote{ \url{https://creately.com/}}, EdrawMax\footnote{ \url{https://edrawmax.wondershare.com/}}, FigJam\footnote{ \url{https://www.figma.com/}}). We also found web-based tools that explicitly advertise support for CLD, such as Kumu\footnote{ \url{https://kumu.io/}}, causal-loops.com\footnote{ \url{https://www.causal-loops.com/}} and Loopy\footnote{ \url{https://ncase.me/loopy/}}. Although these tools facilitate drawing CLDs and, in some cases, provide rich visualization and collaboration features, they treat diagrams essentially as graphical artifacts: they do not maintain the underlying CLD structure as first-class data, do not automatically identify feedback loops or archetypes, and do not offer support for checking polarity assignments, modeling rules, or model consistency. As a consequence, the burden of ensuring that CLDs are well-defined, consistent, and analytically useful falls entirely on modelers, making the activity error-prone and time-consuming. 

We also searched the Internet and found only two prototypes devoted to CLDs. LoopX \citep{schoenberg2019} generates CLDs from pre-built XMILE models and targets simulation rather than CLD construction from scratch. More recently, \cite{bernasconi2025cld} presented CLD-Explorer, a web-based prototype aimed at CLD exploration with automated feedback-loop extraction. However, it focuses on structural analytics and requires importing an existing CLD (e.g., via a Loopy link), rather than supporting full CLD construction or archetype identification.

CLDs can support several SE activities, particularly those that require understanding how technical and organizational factors interact over time. One example is the Causal Analysis and Resolution (CAR) process area of the Capability Maturity Model Integration (CMMI), which aims at identifying the root causes of problems or defects and implementing effective corrective actions \citep{isaca2024cmmi}. By explicitly representing causal relationships, feedback loops, and archetypes, CLDs can help teams move beyond symptom-focused discussions and reason about how recurring defects or delays emerge from underlying structures, thereby supporting well-informed diagnosis, effective intervention, and continuous improvement \citep{sbes_Unveiling_Julia, sterman2000business}. CLDs can also contribute to requirements engineering \citep{williams1999framework} by enabling a systemic view of the software organization, the application domain, and the relationships among variables associated with them \citep{sbes_Unveiling_Julia}. In this way, they complement traditional requirements artifacts that focus on functionalities or constraints, adding an explicit representation of how decisions and conditions in one part of the system may influence others.

Given the promising use of CLD in SE and the need for a tool that does more than simple diagramming, we developed \textbf{CaLMo} (\textit{\underline{Ca}usal \underline{L}oop Diagram \underline{Mo}deler}). CaLMo supports users in creating and analyzing CLDs by enabling them to define variables and relationships between them, and by automatically identifying feedback loops and archetypes. In contrast to general-purpose diagramming tools that treat CLDs as drawings, CaLMo represents CLDs as structured models (with variables and relationships as first-class data) and leverages this representation to perform consistency checks, prevent common modeling mistakes, and drive automated analyses, including archetype detection. Currently, the engine detects eight core system archetypes \citep{kim1998systems} and provides visualization mechanisms (such as color coding and legends) to help users interpret complex and overlapping systemic structures.

CaLMo was first introduced by \citet{calmo_v1}, which provided general information about the first version of the tool. This paper extends our previous work on CaLMo mainly by: (i) evolving the tool to identify instances of eight archetypes and provide a visualization engine capable of detecting and visually distinguishing the archetypes directly in CLDs, including explicit support for overlapping archetypes on the same variables; (ii) detailing CaLMo's requirements and refining CaLMo's features, resulting in a new release of the existing web-based tool; (iii) improving the paper's background to provide knowledge about the eight archetypes addressed in the tool; (iv) reporting a study performed in a software organization to evaluate CaLMo, providing initial evidence that the tool can support software professionals in creating more consistent CLDs; (v) extending the illustrative scenario; and (vi) providing a more comprehensive discussion about related tools.

The remainder of this paper is organized as follows. Section~\ref{sec:background} provides the background for the paper, addressing ST, CLD, and the archetypes considered in this work. Section~\ref{sec:illustrativeAppScenario} presents an illustrative application scenario that exemplifies the use of CLDs to support SE tasks. Section~\ref{sec:toolRequirements} describes CaLMo's requirements, structural model, and architecture. Section~\ref{sec:features} presents the main features of CaLMo and illustrates its use through screenshots. Section~\ref{sec:evaluation} reports a study to evaluate the use of CaLMo in practice. Section~\ref{sec:discussion} discusses implications of our work. Section~\ref{sec:tool-comparison} positions CaLMo with respect to other tools that can be used for building CLDs. Finally, Section~\ref{sec:conclusion} presents our final considerations.

\section{Background}
\label{sec:background}

ST is grounded in General Systems Theory \citep{von1968general}. At its core, this theoretical perspective emphasizes that the behavior of a system cannot be fully explained by analyzing its components in isolation. Instead, it emerges from the interactions among interdependent elements \citep{drack2007paul}. ST focuses on feedback, delays, and non-linear relationships, and seeks to understand how these structures give rise to characteristic patterns of behavior over time \citep{meadows2008thinking}. 

ST has been used in industry and academia for years \citep{sterman2000business, meadows2008thinking}. Its value lies in enabling the analysis of systemic structures and behavioral patterns that underlie persistent challenges. In SE, ST helps understand software organizations to identify leverage points and actions aiming at process and product improvement. It has been used mainly in Requirements Engineering and Project Management contexts. For example, it can be used to model how schedule pressure, refactoring effort, defect rates, and team morale interact over time; how investment in quality practices affects rework and lead time; and how technical debt accumulates and constrains future development \citep{sbes_Unveiling_Julia}.  

Among the ST modeling tools, CLD has emerged as the most prominent in SE \citep{sbes_Unveiling_Julia}. A CLD consists of \textit{variables} connected by \textit{causal links} (relationships)\footnote{In this paper, we use \textit{causal link} and \textit{relationship} terms as synonymous to refer to the connection between two variables in a CLD.}, which express the direction and type of influence between the variables. These links may be \textit{positive}, denoting that changes in the source variable lead to changes in the same direction in the target, or \textit{negative}, indicating an inverse relationship \citep{sterman2000business}. Causal links may also include \textit{delays}, indicating that the impact of a change in the source variable is not immediate but materializes over time in the target variable \citep{meadows2008thinking}. When connected in closed chains, these links form \textit{feedback loops}, which are fundamental to understanding system behavior over time. There are two main types: \textit{reinforcing feedback loops}, which amplify changes and may lead to exponential growth or decline, and \textit{balancing feedback loops}, which counteract change and work toward system stability and equilibrium \citep{meadows2008thinking}.

A significant advantage of using CLDs is their ability to uncover recurring behavioral structures known as \textit{archetypes}. They characterize generic configurations of feedback loops and variables that tend to produce specific patterns of behavior. They act as diagnostic templates that help detect systemic issues early and reason about their long-term consequences. By matching portions of a CLD to a given archetype, it is possible to recognize typical symptoms, uncover underlying systemic causes, and reason about leverage points and candidate interventions associated with that pattern.

An archetype is usually described by the typical problem situation it addresses, the modeling pattern (i.e., a generic CLD) that reveals the archetype, and guidelines or leverage points for intervening in the system. Therefore, once a given archetype is recognized in a CLD, one can draw on prior experience and literature to reason about expected behaviors and candidate interventions \citep{kim1992system, kim1998systems}. Next, we summarize the eight core archetypes defined by \citet{kim1998systems} and addressed in CaLMo. As an example, we illustrate the modeling pattern of one archetype. Further information about the archetypes, including images of their modeling patterns, can be found in \citet{kim1998systems}.  

\textbf{Fixes that Fail:} Captures situations in which a problem is addressed through quick fixes that provide short-term relief but generate unintended consequences in the longer term. Structurally, the archetype comprises a balancing loop that represents the symptomatic solution (reducing the problem symptom) and a reinforcing loop that captures side effects that eventually worsen the underlying condition. As the problem resurfaces, often at a more severe level, decision-makers tend to apply the same fix again, creating a vicious cycle. Recognizing instances of this archetype in a CLD helps teams distinguish between symptomatic and structural solutions: instead of repeatedly investing in short-term fixes, they can focus on interventions that act on the underlying causes (e.g., refactoring critical components, optimizing queries, or improving architecture), reducing the likelihood of recurrence and leading to more sustainable improvements. 

\begin{figure}[htb]
    \centering
    \includegraphics[width=1\linewidth]{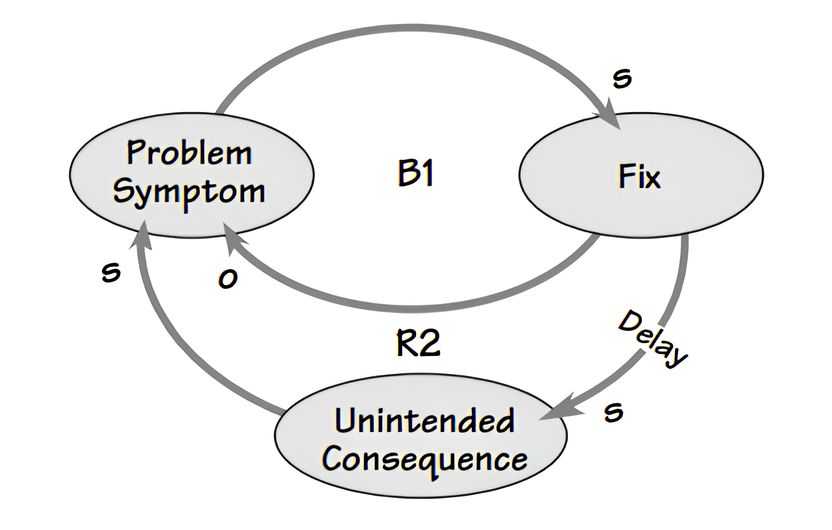}
    \caption{\textit{Fixes that Fail} archetype \citep{kim1998systems}.}
    \label{fig:ftf_systems-basics}
\end{figure}

Figure~\ref{fig:ftf_systems-basics} illustrates the modeling pattern that characterizes the Fixes that Fail archetype. Directed arrows denote causal links between variables, and link polarities indicate the sign of the relationship: \textit{s} (same) corresponds to a \textit{positive} link, whereas \textit{o} (opposite) corresponds to a \textit{negative} link. The labels B1 and R2 identify the two feedback loops that define the archetype: the balancing loop (B1) captures the intended short-term effect of applying a fix to reduce the problem symptom, while the reinforcing loop (R2) captures the unintended consequences that build up over time and amplify the original symptom. The delay notation indicates that the unintended consequences emerge only after some time, masking long-term deterioration behind short-term improvements.

\textbf{Shifting the Burden:} Describes situations in which symptomatic solutions compete with structural solutions that address the root causes of a problem. The structure includes two balancing loops: one for the symptomatic solution, which quickly reduces the perceived problem, and another for the fundamental solution, which requires more time and effort. A reinforcing loop captures the erosion of the capacity or willingness to invest in the fundamental solution as reliance on symptomatic fixes grows. Identifying this pattern in a CLD helps teams make this trade-off explicit: instead of continually allocating effort to urgent corrections, they can reason about how much to invest in structural improvements and how to phase out reliance on symptomatic fixes. This shift in focus supports more sustainable quality improvements, reduces chronic firefighting, and aligns local decisions with long-term process and product goals.

\textbf{Limits to Success:} Represents situations in which an initially successful growth process slows down or stagnates due to limiting factors that become active as the system expands. The underlying structure combines a reinforcing loop, which drives growth, with a balancing loop, which captures constraints such as resource limitations, capacity bottlenecks, or environmental limits. The resulting behavior typically shows an initial phase of rapid growth followed by deceleration and eventual stabilization or decline. When a CLD reveals this pattern, teams are encouraged to move beyond simply ``pushing'' the reinforcing side of the system (e.g., adding more people or demanding more features) and to investigate which specific constraints are acting as limits to growth. This perspective supports targeted interventions, such as investing in code quality, tooling, or knowledge sharing, to raise or remove those limits, enabling sustainable performance instead of repeated cycles of acceleration and slowdown.

\textbf{Drifting Goals:} Describes a dynamic in which, faced with persistent gaps between desired performance and actual performance, decision-makers gradually lower their goals instead of addressing root causes. Structurally, the archetype comprises two balancing loops: one that attempts to close the gap by improving performance and another that closes the gap by reducing the goal. Over time, repeated goal adjustments can erode standards and normalize suboptimal performance. When this pattern is made explicit in a CLD, it becomes easier to question whether changes in targets are legitimate adaptations or merely a way of hiding structural problems. This, in turn, invites teams to protect key goals from erosion (e.g., by defining non-negotiable quality criteria), to invest in actions that genuinely improve performance, and to use metrics and review rituals to detect and counteract gradual degradation of standards.

\textbf{Growth and Underinvestment:} Extends \textit{Limits to Success} by explicitly modeling investment decisions in capacity. The structure includes a reinforcing loop that drives growth, a balancing loop that represents the effect of constraints, and a second balancing loop that adjusts capacity based on perceived performance gaps. Delays in recognizing the need for investment, deciding to invest, and realizing the effect of investments can lead to chronic underinvestment and a downward spiral in performance. By uncovering this archetype in a CLD, organizations can better argue for timely and sustained investments in capacity rather than relying on short-term coping strategies, such as overloading existing teams. The pattern helps clarify how postponing or cutting investments today constrains future performance, and supports framing capacity-building initiatives (e.g., hiring, training, automation, or architectural work) as necessary conditions for maintaining growth, instead of optional cost items that can be indefinitely deferred.

\textbf{Success to the Successful}: Describes a competitive dynamic in which resources are allocated preferentially to actors that are already successful, reinforcing their advantage and making it increasingly difficult for others to catch up. The structure consists of two reinforcing loops linked by a shared resource allocation mechanism: success leads to more resources, which lead to more success, while the lack of resources hinders the other actor’s performance. When this structure appears in a CLD, it helps teams examine whether their resource allocation policies are unintentionally reinforcing an excessive concentration of investment. It also supports discussing alternative policies—such as minimum support levels or dedicated budgets for less favored teams—to reduce structural disadvantage and foster more balanced capability development.

\textbf{Escalation:} Captures competitive situations in which two or more actors respond to each other’s actions by increasing their own efforts, leading to an escalating cycle. The structure comprises two balancing loops, each representing one actor’s attempt to maintain or improve its relative position. However, because each actor’s response triggers a counter-response from the other, the combined effect is often a self-reinforcing escalation pattern. When an Escalation dynamic appears in a CLD, one can question whether the underlying competitive scheme is beneficial for the organization as a whole. This perspective supports redesigning incentives and interaction mechanisms, for instance, by introducing shared goals or joint metrics, so that teams are encouraged to improve performance without triggering destructive competition and systematic overreaction.

\textbf{Tragedy of the Commons:} Describes situations in which multiple actors exploit a shared resource to maximize individual gains, eventually degrading the resource and harming all participants. The structure involves reinforcing loops, representing the benefits of increased individual use, and balancing loops, representing the depletion of the shared resource. A characteristic aspect is that the consequences of individual decisions on the condition of the shared resource are not immediately perceived at the local level, which encourages continued overuse even when the cumulative impact is already harmful. When this pattern is identified in a CLD, it becomes clearer how individually rational decisions aggregate into systemic overload of the shared resource. This helps teams reason about which governance mechanisms are needed and where to apply them in the structure, increasing the chances that quotas, scheduling policies, monitoring, or incentive schemes will effectively change behavior and contribute to preserving the shared resource over time.

We can note that some archetypes are related to others. Three archetypes capture more intuitive and basic dynamics: \textit{Fixes that Fail}, which focuses on quick fixes that generate unintended consequences, \textit{Shifting the Burden}, which generalizes this situation by contrasting symptomatic solutions with fundamental ones, and \textit{Limits to Success}, which emphasizes how growth is constrained by limiting factors. The other archetypes can be seen as refinements or extensions of these basic patterns: \textit{Drifting Goals} is closely related to \textit{Shifting the Burden}, but instead of investing in structural solutions it closes the gap by lowering the performance standard itself (i.e., relaxing the goal); \textit{Growth and Underinvestment} extends \textit{Limits to Success} by making investment (or lack thereof) in capacity explicit; \textit{Success to the Successful} captures reinforcing allocation of resources to already successful agents; and \textit{Escalation} and \textit{Tragedy of the Commons} generalize competitive and resource-sharing dynamics to multi-agent settings.

\section{Illustrative Application Scenario}
\label{sec:illustrativeAppScenario}

Before presenting CaLMo, in this section, we describe a scenario in which CLDs were used to support SE tasks. Our goal is to provide the reader with a real-world scenario in which CLDs were applied and use this scenario later as an example to demonstrate CaLMo's use. The scenario is detailed in \citet{FirstStep_paulo}, which presents a case study carried out by the last two authors of this paper. In that study, CLDs were applied to support the implementation of agile practices in a software organization. The Brazilian organization, referred to here as Organization A, collaborates with a European partner, Organization B, to deliver software products to clients abroad. Organization B elicits requirements from clients, and Organization A is in charge of developing the corresponding software. As a consequence of the increasing number of projects and team members, added to the lack of flexible processes, some problems emerged, such as projects being late and over budget, increase in software defects, overloading of the teams due to rework on software artifacts, and communication issues among client, Organization A, and Organization B.

\begin{figure}[htb]
    \centering
    \includegraphics[width=0.9\linewidth]{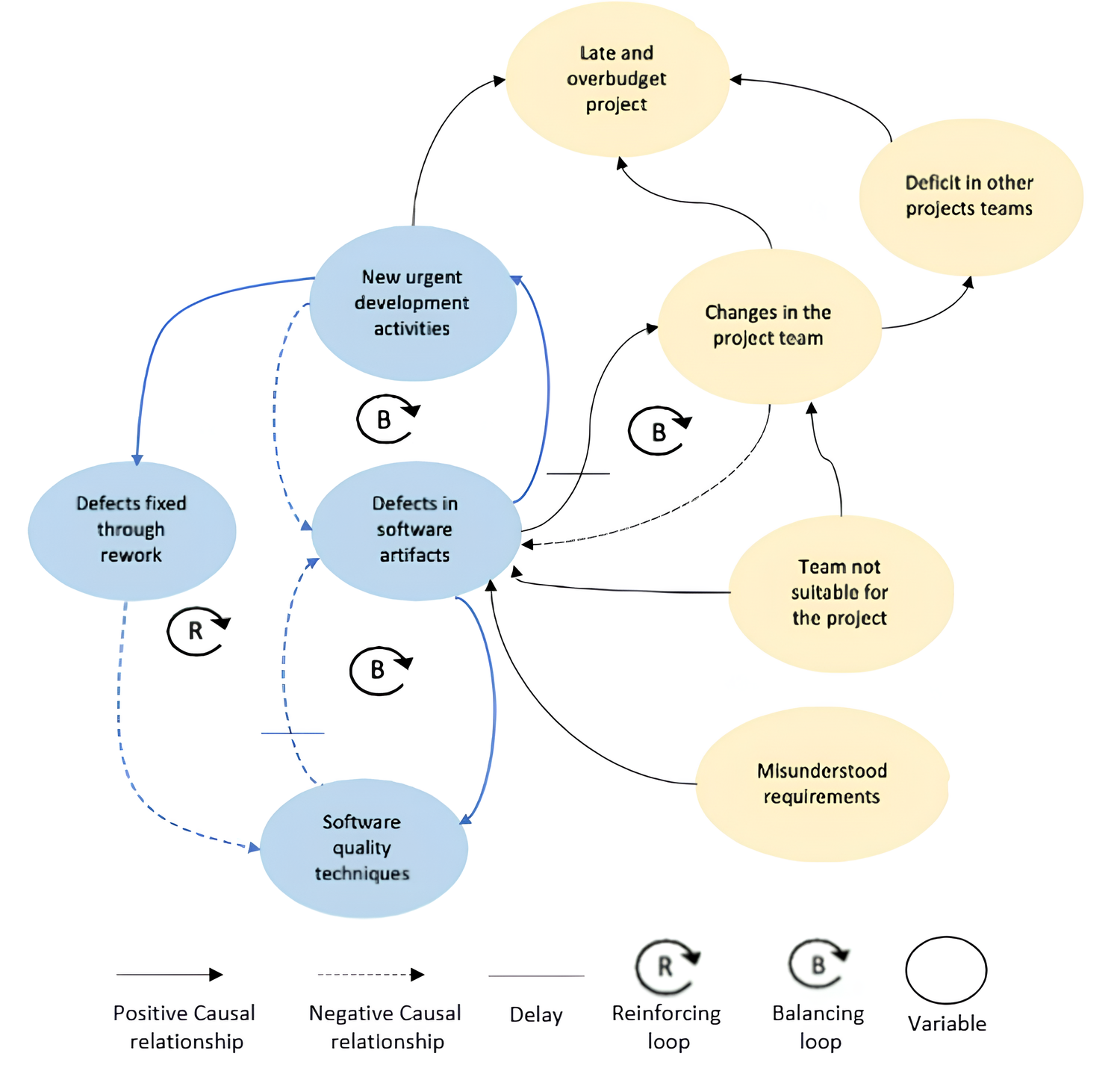}
    \caption{Fragment of CLD (1) (adapted from \citep{FirstStep_paulo}).}
    \label{fig:cld-shifttheburdenPaulo}
\end{figure}

Aiming to minimize these problems, Organization A decided to implement agile practices. The researchers adopted an ST-based approach to identify the practices suitable for the organization and leverage points that the practices should focus on. The first steps were to understand the organization and build a systemic view. For that, the researchers used CLDs. Figure~\ref{fig:cld-shifttheburdenPaulo} illustrates a fragment of a CLD developed in the study. The elements in blue in the figure form a modeling pattern that reveals the presence of the archetype \textit{Shifting the Burden}. Next, we briefly describe the organizational scenario represented in the CLD.

As previously said, Organization B is responsible for eliciting requirements from the client, specifying and sending them to Organization A to develop the software. The development teams of Organization A often misunderstand requirements that describe the software, component, or functionality to be developed, since Organization B produces requirements poorly specified, neither adopting a proper technique nor following a pattern to describe them. \textit{Misunderstood requirements} contribute to increasing the number of \textit{Defects in software artifacts}, since design, code, and test are produced based on the requirements informed by Organization B. As defects accumulate, Organization A mobilizes (and often overloads) the development team to fix them through \textit{New urgent development activities}, which increase \textit{Defects fixed through rework} and temporarily reduce the stock of \textit{Defects in software artifacts}. These urgent activities are performed as fast as possible, aiming not to delay other tasks, and therefore often bypass software quality best practices, contributing to higher project cost and time (\textit{Late and over-budget project}). In parallel, the growth of \textit{Defects in software artifacts} also increases the pressure to adopt \textit{Software quality techniques}, which, when systematically applied, tend to reduce defect recurrence in a more sustainable way. At the same time, increases in \textit{Defects fixed through rework} are associated with a reduced emphasis on \textit{Software quality techniques}, reflecting a preference for reactive over preventive approaches.

The CLD fragment in Figure~\ref{fig:cld-shifttheburdenPaulo} highlights in blue an instance of the \textit{Shifting the Burden} archetype, and shows three balancing feedback loops and one reinforcing feedback loop. To deal with \textit{Defects in software artifacts}, the organization often resorts to urgent corrective efforts by overloading the development team with \textit{New urgent development activities}, which temporarily reduce the defects. However, these quick fixes typically bypass best practices in software quality, contributing to increased project costs and delays (\textit{Late and over-budget projects}). At the same time, the presence of defects also drives the adoption of \textit{Software quality techniques}, which, when applied, help reduce defect recurrence in a more sustainable way. The \textit{Shifting the Burden} archetype emerges as the organization repeatedly favors symptomatic solutions (urgent development) over fundamental ones (quality practices). This dynamic forms a reinforcing loop where temporary fixes mask the deeper issue, reducing the perceived need for structural improvements and ultimately perpetuating the cycle of rework and overload.

\begin{figure}[htb]
    \centering
    \includegraphics[width=0.9\linewidth]{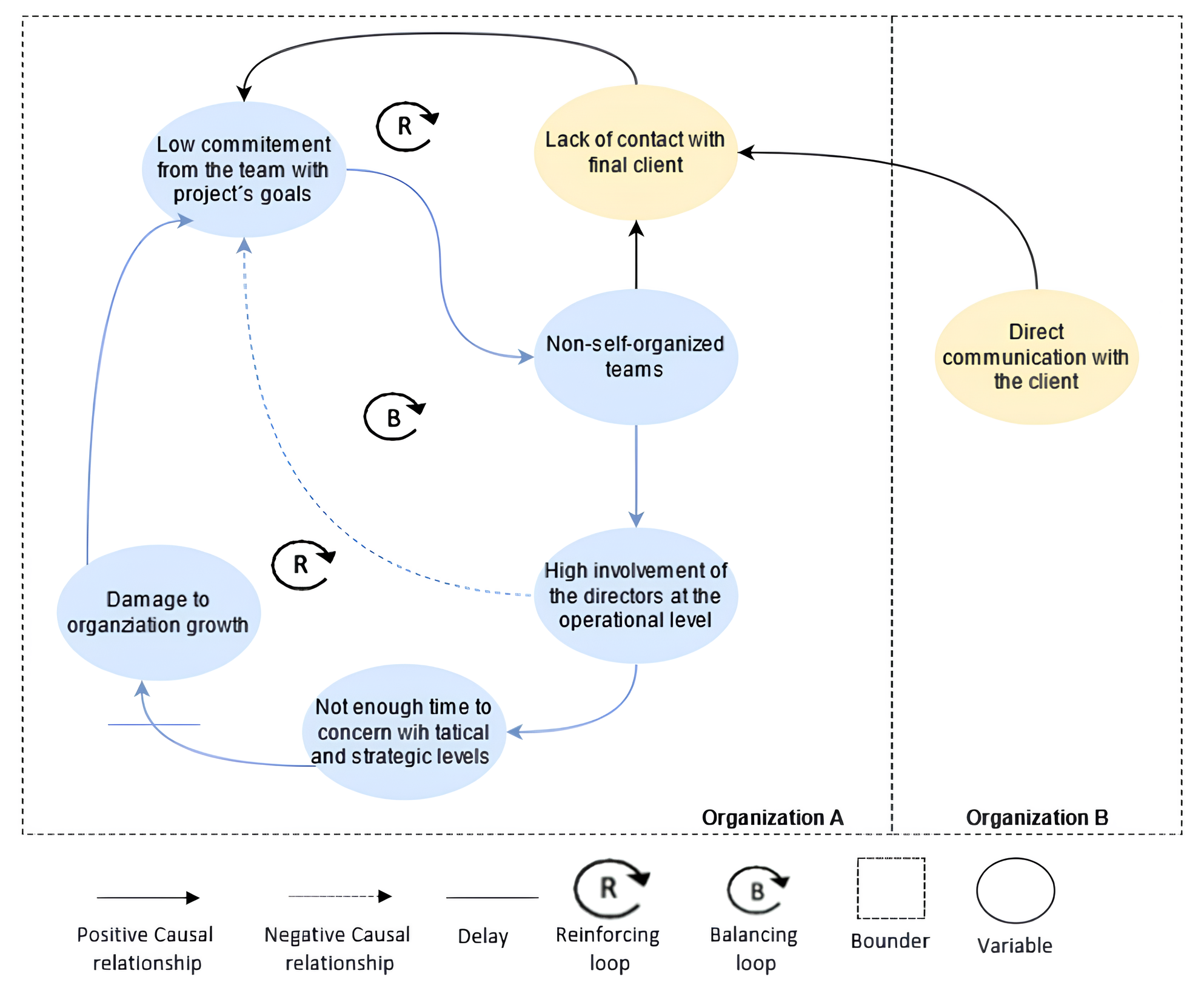}
    \caption{Fragment of CLD (2) \citep{FirstStep_paulo}.}
    \label{fig:cld-fixesthatfailPaulo}
\end{figure}

Figure \ref{fig:cld-fixesthatfailPaulo} illustrates a fragment of another CLD developed in the study. The elements in blue represent an instance of the \textit{Fixes that Fail} archetype. In the figure, Organization B is responsible for \textit{Direct communication with the client}, which leads Organization A to experience \textit{Lack of contact with the final client}. This causes  \textit{Low commitment from the team with the project's goals}, since the team is not empowered and loses motivation. This, in turn, contributes to \textit{Non-self-organized teams} because the team members do not have the opportunity to implement values and practices to become self-organized, which reinforces \textit{Lack of contact with the final client}, forming a reinforcing loop that keeps teams distant from the client.

\textit{Non-self-organized teams} also contributes to a \textit{High involvement of the directors at the operational level}, leaving \textit{Not enough time to concern with tactical and strategic levels} and causing \textit{Damage to organization growth} after a delay, because the directors need to support the teams to solve problems and do not have time to plan and implement strategies that allow getting new clients, reducing costs, etc. This contributes to \textit{Low commitment from the team with the project's goals}. In addition, \textit{High involvement of the directors at the operational level} tends to reduce \textit{Low commitment from the team with the project's goals}. The variables and relationships referred in this paragraph reveal an instance of the \textit{Fixes that Fail} archetype, which is composed of a balancing feedback loop that is intended to achieve a particular result or fix a problem, and a reinforcing feedback loop of the unintended consequences. The balancing feedback loop occurs when \textit{Non-self-organized teams} increase the \textit{High involvement of the directors at the operational level} as a short-term corrective action to support day-to-day problem solving. This involvement tends to reduce \textit{Low commitment from the team with the project's goals}, counteracting the original symptom and characterizing a balancing loop. The reinforcing feedback loop captures the unintended consequences of this fix: as \textit{High involvement of the directors at the operational level} increases, there is \textit{Not enough time to concern with tactical and strategic levels}, which, after a delay, results in \textit{Damage to organization growth}. This, in turn, contributes to \textit{Low commitment from the team with the project's goals}, which increases \textit{Non-self-organized teams}, ultimately requiring even more \textit{High involvement of the directors at the operational level}, thus forming a reinforcing loop. 

In the case study reported by \citet{FirstStep_paulo}, the researchers created CLDs using general drawing tools (e.g., PowerPoint and Visio) and spent much effort creating and evolving CLDs together with the organization members. Each CLD was created separately, without integration with others. As a consequence, the consistency checking (e.g., ensuring that a variable has the same name in different CLDs) was made manually and was prone to errors. Similarly, archetype identification was performed manually, requiring additional expertise and effort and limiting scalability as the models evolved.

\section{CaLMo's Requirements and Architecture}
\label{sec:toolRequirements}

To develop CaLMo, first, we established the tool's scope by defining its functional and non-functional requirements. For that, we analyzed documents (books, papers, etc.) and talked to experts in ST and CLD. Moreover, we developed a low-fidelity prototype to help us capture the requirements, define the main functionalities, and design a draft for the user interface. Once the requirements were defined, we established the tool's architecture, implemented it, and validated it through testing. All the authors participated in requirements specification activities (elicitation, modeling, documentation, verification, and validation). Implementation and testing activities were performed by the first and third authors and were carried out incrementally. The other authors supervised the work and evaluated the results. During the development process, in addition to the authors, four external researchers provided feedback about the tool. In this section, we present information about CaLMo's requirements, structural model, and architecture. The full specification of CaLMo is available in \citet{calmo-spec-2026}. 

\subsection{Requirements}
\label{subsec:req-usecase}

Table~\ref{tab:functional-reqs} presents an overview of the \textit{functional requirements} (FR) defined for CaLMo. For simplification, in the table, we grouped some requirements (e.g., FR05 groups eight requirements, each one referring to a specific archetype).  

At a high level, the requirements can be classified into four categories: \textit{core CLD modeling} (FR01--FR03, FR08), which addresses CLD generation and management; \textit{feedback-loop and archetype support} (FR04--FR05), referring to the automatic identification of balancing and reinforcing feedback loops and instances of eight archetypes; \textit{visualization and interpretation support} (FR06--FR07, FR09), which supports CLD visualization, the exploration of identified loops and archetypes, and the interpretation of system behavior; and \textit{knowledge and user guidance} (FR10), which provides foundational CLD knowledge and step-by-step guidance to help users create a CLD.

\begin{table*}[!htb]
    \centering
    \small
    \caption{Functional Requirements (FR).}
    \label{tab:functional-reqs}
    \begin{tabular}{@{}cp{0.68\textwidth}c@{}}
    \hline\hline
    \textbf{ID} & \textbf{Description} & \textbf{Dependency} \\
    \hline
    FR01 & The system must allow the user to register variables to be included in CLDs, requiring the variable name and an optional description. & -- \\
    FR02 & The system must allow the user to create relationships between variables, specifying, for each relationship, the variables involved, the direction (source and target), and the type (positive or negative). & FR01 \\
    FR03 & Given a set of recorded variables and relationships, the system must generate the corresponding CLD. & FR02 \\
    FR04 & When creating a CLD, the system must identify its reinforcing and balancing loops. & FR03 \\
    FR05 & When creating a CLD, the system must identify instances of the following archetypes: Fixes that Fail, Shifting the Burden, Limits to Success, Drifting Goals, Growth and Underinvestment, Success to the Successful, Escalation and Tragedy of the Commons. & FR04\\
    FR06 & When presenting a CLD for the user, for each relationship, the system must show whether it is negative or positive. & FR03 \\
    FR07 & When presenting a CLD for the user, the system must inform about the feedback loops and archetype instances of which a variable is part. & FR03 \\
    FR08 & The system must allow the user to manage (visualize variables and relationships, save, edit, delete) their CLDs. & FR01, FR03 \\
    FR09 & The system must allow the user to reposition the graphical elements of a CLD. & FR03\\
    FR10 & The system must provide knowledge about CLD and guidance on what the user should do to create it. & -- \\
    \hline\hline
    \end{tabular}
\end{table*}

To complement the functional requirements, we defined rules to ensure the conceptual integrity of the created CLDs  (we call them \textit{integrity rules} - IR).  Table~\ref{tab:business-rules} presents some of them.  IR01--IR07 operationalize CLD correctness constraints enforced during CLD generation (FR03), preventing structurally invalid variables, relationships, and feedback loops.

\begin{table*}[!htb]
    \centering
    \small
    \caption{Integrity Rules (IR).}
    \label{tab:business-rules}
    \begin{tabular}{@{}cp{0.80\textwidth}@{}}
    \hline\hline
    \textbf{ID} & \textbf{Description} \\
    \hline
    IR01& In a CLD, a variable must be related to at least one other variable. \\
    IR02& In a CLD, a variable cannot be related to itself. \\
    IR03& In a CLD, if there is a positive relationship between two variables, there cannot be a negative relationship in the same direction between those variables.  \\
    IR04& In a CLD, if there is a negative relationship between two variables, there cannot be a positive relationship in the same direction between those variables.  \\
    IR05& In a CLD, a relationship connects exactly two variables, with one as the source and the other as the target.  \\
    IR06& In a CLD, a feedback loop must include at least two variables interconnected by causal links that form a closed cycle.  \\
    IR07& In a CLD, the same set of variables and causal links cannot simultaneously constitute both a reinforcing and a balancing feedback loop. \\
    \hline\hline
    \end{tabular}
\end{table*}

Finally, to cover the non-functional aspects required by CaLMo, we defined the \textit{non-functional requirements} (NFR) shown in Table~\ref{tab:nonfunctional-reqs}.

\begin{table*}[!htb]
    \centering
    \small
    \caption{Non-Functional Requirements (NFR).}
    \label{tab:nonfunctional-reqs}
    \begin{tabular}{@{}cp{0.65\textwidth}c@{}}
    \hline\hline
    \textbf{ID} & \textbf{Description} & \textbf{Category} \\
    \hline
    NFR01 & The system interface must automatically adapt to different devices (mobile phones, laptops, tablets). & Responsiveness \\
    NFR02 & The system must provide guidance on what the user is expected to do. & Usability \\
    NFR03 & The system must control access, ensuring that the user manages only the CLDs created by them.& Security \\
    NFR04 & The system must use color differentiation to identify archetypes in a CLD. & Usability \\
    NFR05 & The system must be available on the internet. & Availability \\
    NFR06 & The system must be accessible from different web browsers (Chrome, Safari, and Firefox). & Portability \\
    \hline\hline
    \end{tabular}
\end{table*}

\subsection{Structural Model}
\label{subsec:struct-model}

\begin{figure}[htb]
    \centering
    \includegraphics[width=1\linewidth]{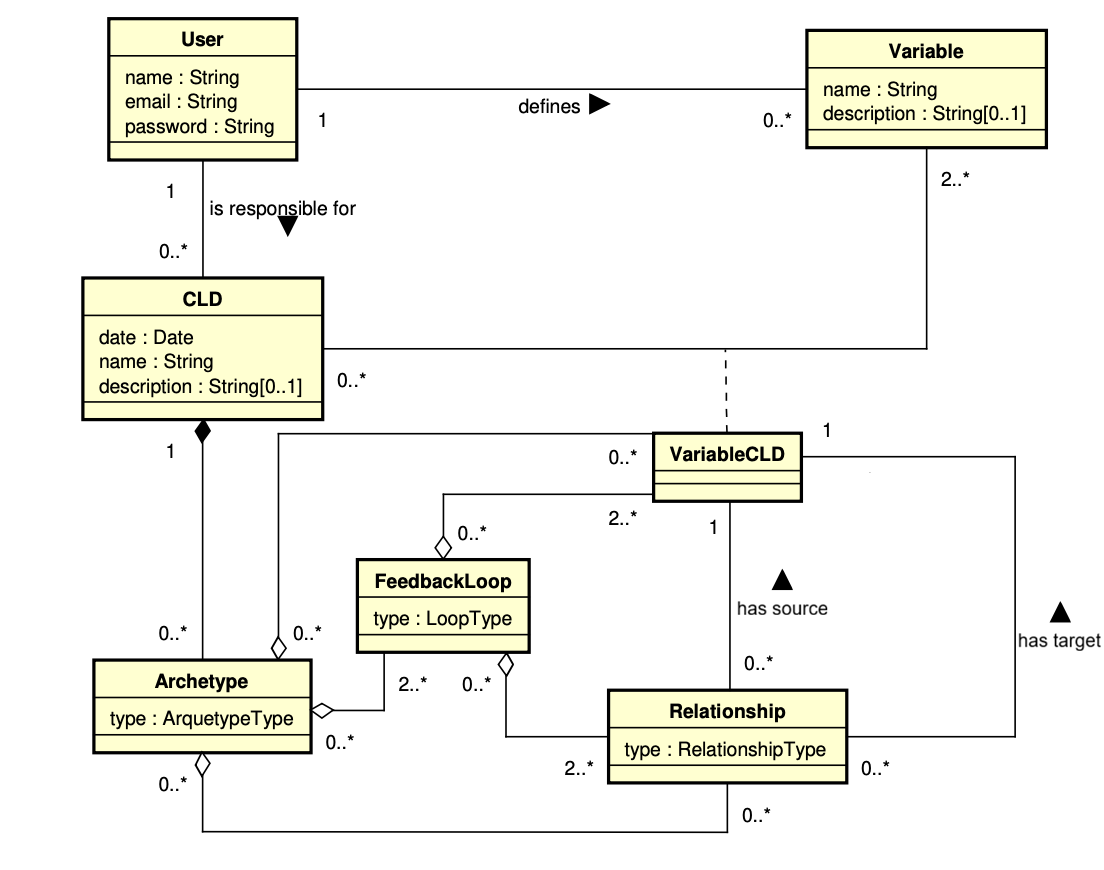}
  \caption{CaLMo's structural model (class diagram).}
    \label{fig:classDiagram}
\end{figure}

Figure~\ref{fig:classDiagram} shows CaLMo's structural model as a class diagram. The model provides the underlying data structure for storing all CLD-related information, including variables, relationships, polarity, feedback loops, and archetypes. By formalizing these elements and their associations, the design ensures consistent persistence of created CLDs and enables analytical features such as the automatic detection and visualization of loops and archetypes.

In this model, enumerated types are used to represent key domain concepts: \textit{LoopType} (with values \textit{Balancing} and \textit{Reinforcing}); \textit{RelationshipType} (with values \textit{Positive} and \textit{Negative}); and \textit{ArchetypeType} (with values \textit{Shifting the Burden}, \textit{Fixes that Fail}, \textit{Limits to Success}, \textit{Drifting Goals}, \textit{Growth and Underinvestment}, \textit{Success to the Successful}, \textit{Escalation}, and \textit{Tragedy of the Commons}). The model also encodes many-to-many relationships between variables, CLDs, loops, and archetypes, allowing a variable to appear in multiple CLDs, multiple feedback loops, and multiple archetypes without duplication. 

The model explicitly associates \textit{Archetype} instances with their \textit{Variable} and \textit{Relationship} elements.  It should be noted that these part-of  relationships are necessary (and are not redundant with the part-of relationship between \textit{FeedbackLoop} and \textit{Archetype})  because archetypes may include variables and relationships that are not part of any feedback loop (e.g., limiting/constraint factors in \textit{Limits to Success} and \textit{Tragedy of the Commons} \citep{kim1998systems}).

From a usage perspective, a registered user can create multiple \textit{CLDs} and manage a personal set of \textit{Variable} objects that can be reused across these CLDs. Within each CLD, the user manually creates \textit{Relationship} objects between selected variables, specifying direction and polarity. Based on the resulting structure, CaLMo automatically detects feedback loops and dynamically instantiates the corresponding \textit{FeedbackLoop} objects (and their associations) to represent the identified loops. Similarly, when part of the CLD matches an archetype pattern, the system creates an \textit{Archetype} instance (and its associations) to represent the detected archetype. Therefore, in summary, \textit{Variable} and \textit{Relationship} objects are created by the user when using CaLMo, while  \textit{FeedbackLoop} and \textit{Archetype} instances are automatically identified and recorded by the tool. 

In CaLMo, archetype identification is implemented as logical patterns matching over the structural model. Concretely, the engine evaluates a set of first-order rules over the CLD entities (variables, relationships, and feedback loops) and, when a rule is satisfied, assigns the corresponding \mbox{\textit{ArchetypeType}} to the archetype instance. We defined a first-order rule for each of the eight archetypes considered. The rule below illustrates the specification for recognizing instances of the \textit{Shifting the Burden} archetype. This rule encodes the characteristic three-loop structure of \textit{Shifting the Burden} by requiring two balancing loops and one reinforcing loop connected through shared elements. In practice, this means that archetype identification depends on more than detecting individual cycles, as it requires checking how loops are composed and how they interact with each other.

\begingroup
\vspace{1em}
\begin{center}

\textit{    $\forall$ a:Archetype  $\wedge$ hasArchetypeType (a, \text{Shifting The Burden}) $\rightarrow$ $\exists$ (f1, f2, f3: FeedbackLoop, v1, v2, v3, v4: VariableCLD, r1, r2, r3, r4, r5, r6: Relationship (hasSource(r1, v1) $\wedge$ hasTarget(r1, v2)   $\wedge$ hasSource(r2, v2)$\wedge$ hasTarget(r2, v1) $\wedge$  isPartOf(v1, f1) $\wedge$ isPartOf(v2, f1) $\wedge$ isPartOf(r1, f1) $\wedge$ isPartOf(r2, f1) $\wedge$ hasLoopType(f1, Balancing) $\wedge$hasSource(r3, v2) $\wedge$ hasTarget(r3, v3)$\wedge$ hasSource(r4, v3) $\wedge$ hasTarget(r4, v2) $\wedge$ isPartOf(v2, f2) $\wedge$ isPartOf(v3, f2) $\wedge$ isPartOf(r3, f2) $\wedge$ isPartOf(r4, f2) $\wedge$ hasLoopType(f2, Balancing) $\wedge$ hasSource(r5, v1) $\wedge$ hasTarget(r5, v4) $\wedge$ hasSource(r6, v4) $\wedge$ hasTarget(r6, v3) $\wedge$ isPartOf(v1, f3) $\wedge$ isPartOf(v2, f3) $\wedge$ isPartOf(v3, f3) $\wedge$ isPartOf(v4, f3) $\wedge$ isPartOf(r2, f3) $\wedge$ isPartOf(r4, f3) $\wedge$ isPartOf(r5, f3) $\wedge$ isPartOf(r6, f3) $\wedge$ hasLoopType(f3, Reinforcing) $\wedge$ isPartOf(f1, a) $\wedge$ isPartOf(f2, a) $\wedge$ isPartOf(f3, a)))}
\end{center}
\endgroup

It is important to note that archetype identification also depends on contextual and semantic interpretation. Therefore, although CaLMo identifies archetype occurrences based on structural patterns encoded as first-order logical rules, the presence of a matching structure does not necessarily guarantee that the corresponding systemic behavior is present. Besides matching the structural pattern, the involved variables must have the same meaning as the ones represented in the archetype pattern. For example, an instance of the Fixes that Fail archetype must match the variables, relationships, and loops structure shown in Figure \ref{fig:ftf_systems-basics} and, besides that, its variables must correspond to problem symptom, fix, and unintended consequence. Therefore, domain knowledge plays an essential role in validating and interpreting the identified archetypes. False positives may occur when a CLD structurally matches an archetype pattern, but the variables and causal relationships do not semantically align with the behavior pattern. Conversely, false negatives may occur when the CLD is incomplete (e.g., when relevant causal relationships are missing). Thus, the archetype occurrences identified by CaLMo should be understood as candidates, and human interpretation is needed to validate them.

\subsection{Architecture}
\label{subsec:architecture}

CalMo was designed as a standalone web-based tool. We decided that rather than develop a plugin tied to a specific IDE or modeling platform (e.g., Visual Paradigm), to reduce dependence on particular ecosystems and to broaden accessibility for users with diverse backgrounds, including those who do not work or are not familiar with such platforms. This design choice also supports centralized deployment and browser-based access, which align with portability and availability requirements (NFR05--NFR06).

\begin{figure}[htb]
    \centering
    \includegraphics[width=1\linewidth]{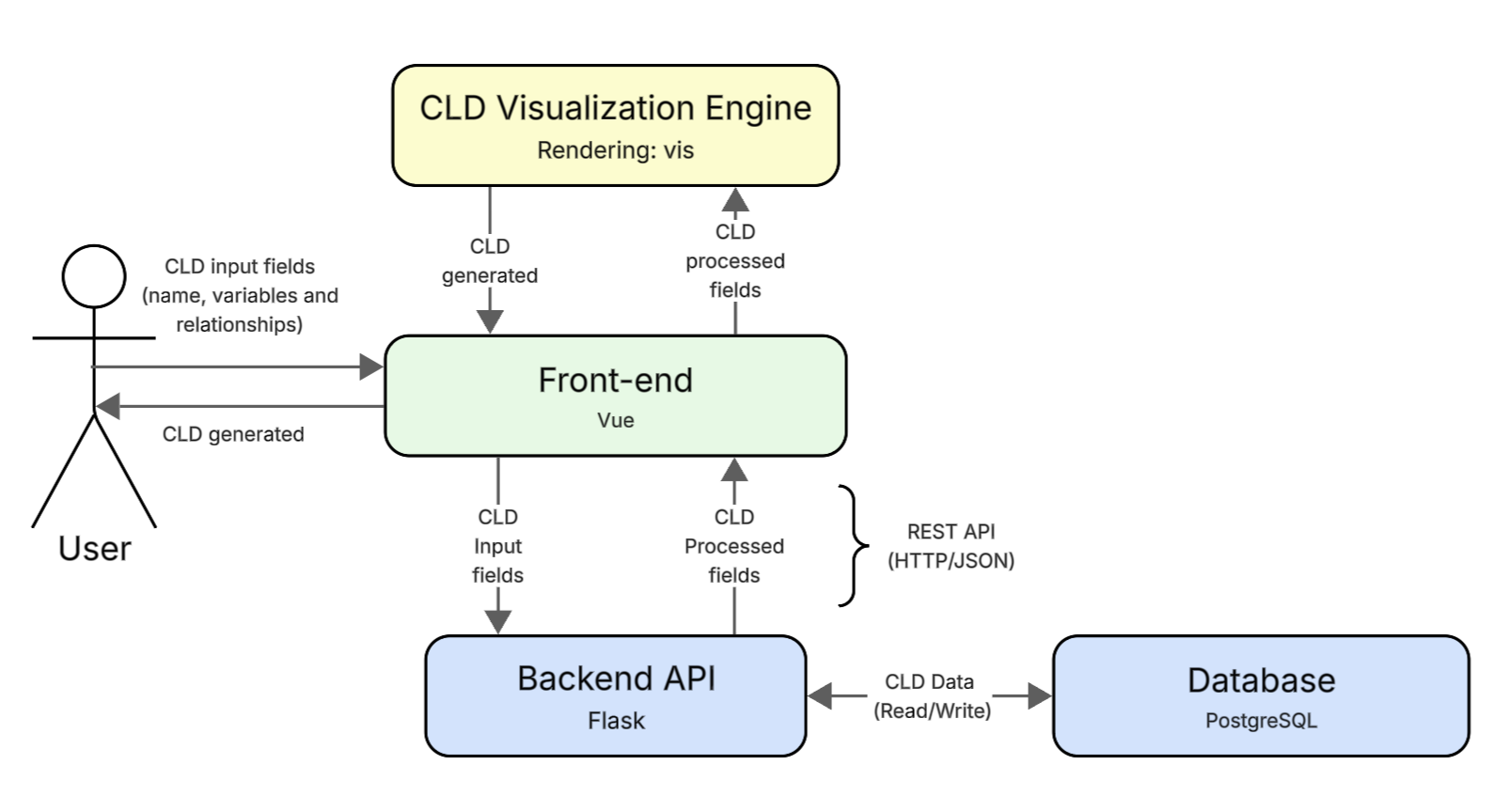}
    \caption{CaLMo's architecture overview.}
    \label{fig:architecture}
\end{figure}

Figure \ref{fig:architecture} presents an overview of CaLMo's architecture. CaLMo's full-stack implementation combines a front-end with a modular back-end service that separates modeling components from the user-facing layer, improving maintainability. User authentication was incorporated into the tool to enable personalized data storage, ensuring data privacy and isolation between accounts.

We developed CaLMo's front end using \textit{Vue.js}\footnote{\url{https://vuejs.org/}}, a \textit{ JavaScript} framework based on a component-oriented structure and the \textit{Model-View-ViewModel} (MVVM) architecture \citep{MicrosoftMVVM}. This architectural pattern separates the user interface (View), the data and application logic (Model), and the intermediary layer (ViewModel) that binds them reactively. MVVM enhances code organization, improves testability, and supports the development of scalable and maintainable interfaces. The Model component of CaLMo’s architecture implements the structural model shown in the class diagram depicted in Figure \ref{fig:classDiagram}.

For state management and navigation, we integrated \textit{Pinia} and \textit{Vue Router}, respectively. Both are the official state management and routing libraries that are recommended for \textit{Vue} applications. To implement the interactive CLD visualization functionality, we used \textit{vis.js}\footnote{\url{https://visjs.org/}}, a powerful data visualization library that enables dynamic node-edge graph rendering with interactive features such as node dragging, relationship visualization with colored arrows, and the ability to display causal polarity symbols ($+$ or $-$) on edges to indicate relationship types, enhancing the user experience when creating and analyzing CLDs.

The back-end was implemented using \textit{Flask}\footnote{\url{https://flask.palletsprojects.com/en/stable/}}, a minimalist micro-framework written in \textit{Python}. \textit{Flask} enables rapid development while offering flexibility by allowing the inclusion of only the required libraries and extensions. The project is organized into distinct layers responsible for business logic, database interaction, and API endpoints. On top of this structure, we implemented specialized algorithms for the identification and classification of feedback loops and archetypes, which operate directly over the CLD model. This modular organization enhances scalability and maintainability, making the system easier to adapt and extend as the project grows.

For data persistence, we used \textit{PostgreSQL}\footnote{\url{https://www.postgresql.org/}}, a relational database system known for its reliability and ability to handle large volumes of information. For easier handling of queries, it was used in conjunction with \textit{SQLAlchemy} ORM, a library that allows interactions with database records using Python objects instead of writing raw SQL, simplifying its use alongside the \textit{Flask} framework. A key feature of this design is the many-to-many relationship between variables and CLDs, allowing users to reuse the same variables across multiple diagrams without duplication, promoting consistency, and enabling comparative analysis of different system representations that share common elements.

\section{CaLMo's Features}
\label{sec:features}

This section presents the core functionalities of CaLMo and describes, step by step, how users can build and analyze CLDs with the tool, using the illustrative scenario from Section~\ref{sec:illustrativeAppScenario} as a running example. CaLMo is publicly accessible at \url{https://dev.nemo.inf.ufes.br/calmo/}. The source code is publicly available under the Creative Commons Attribution 4.0 International (CC BY 4.0) license (see Section~\nameref{sec:artifactAvailability}).

\begin{figure}[!h]
    \centering
    \includegraphics[width=0.9\linewidth]{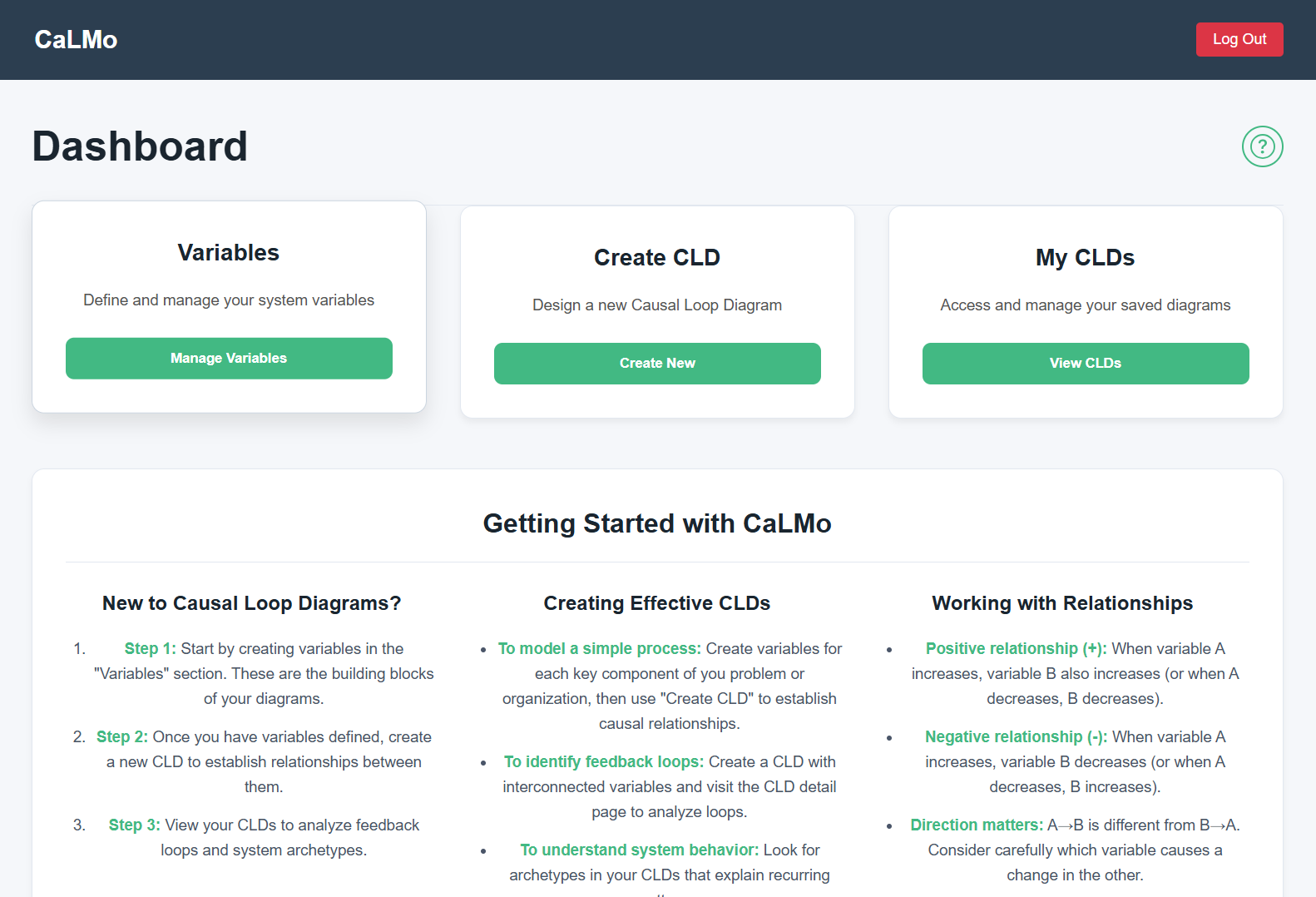}
    \caption{CaLMo's homepage.}
    \label{fig:homepage}
\end{figure}

To start using CaLMo, the user must first access the tool through its web interface. New users are required to create an account to gain full access, enabling storage and management of their diagrams. Once logged in, the user is directed to the Dashboard homepage (Figure~\ref{fig:homepage}), which serves as the central navigation hub, offering immediate access to the core functionalities, which include: \textit{manage variables}, \textit{create CLDs}, and \textit{visualize CLDs}. On this page, the user can also access tutorial resources.

\begin{figure}[htb]
    \centering
    \includegraphics[width=1\linewidth]{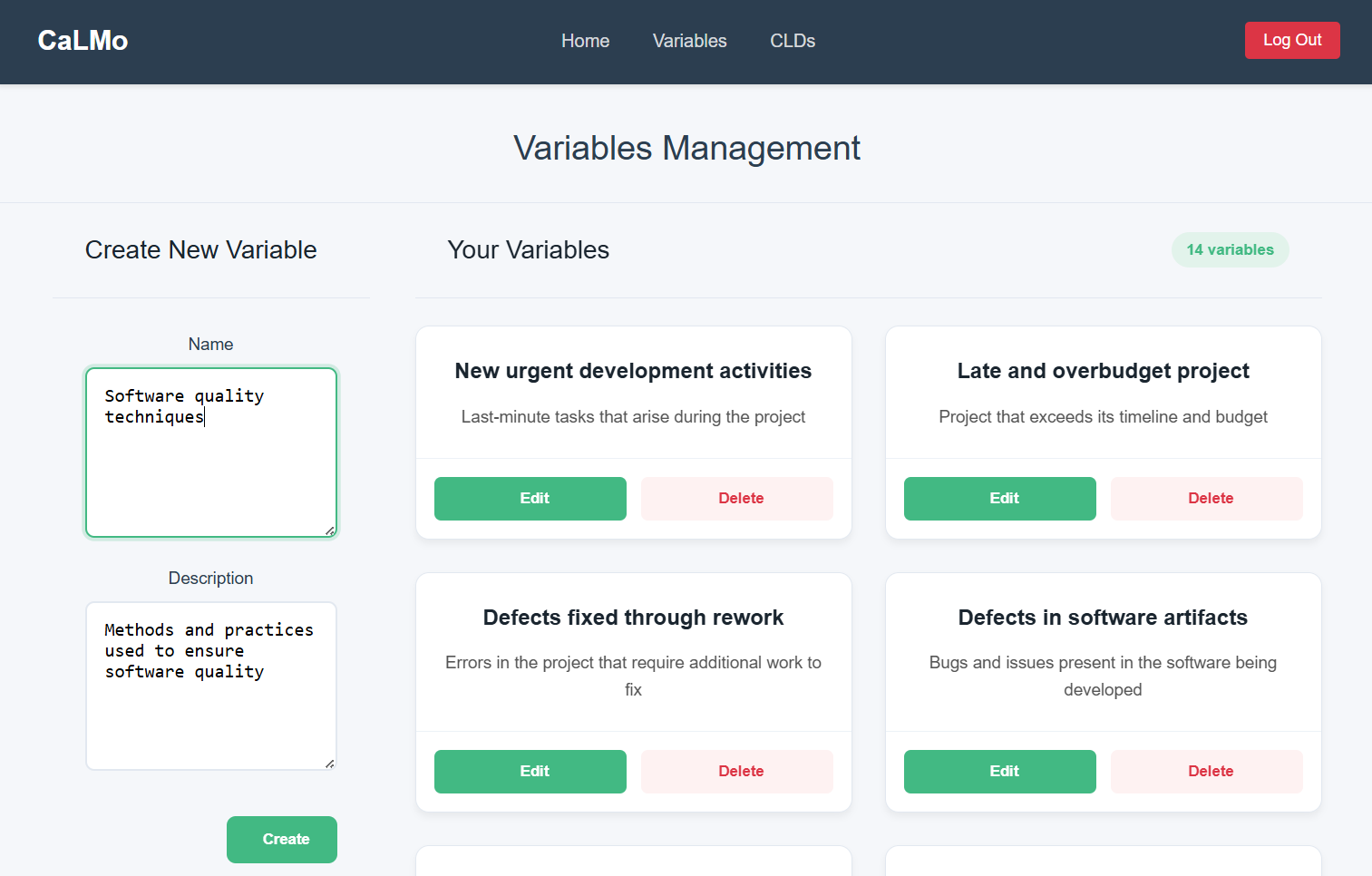}
    \caption{Variable management.}
    \label{fig:variablesPage}
\end{figure}

To create a CLD, the user must first create variables to be included in the CLD. For that, the user clicks the \textit{Manage Variables} button on the homepage and gets to the variables page (Figure~\ref{fig:variablesPage}), where they can record variables that will be later used in CLDs. Each variable must have a name and can have an optional description to enhance the model's clarity and maintainability. Following the scenario described in Section~\ref{sec:illustrativeAppScenario}, Figure~\ref{fig:variablesPage} illustrates some created variables and the addition of the ``\textit{Software quality techniques}'' variable. By recording the variables, the user can add them to several CLDs. In this way, the tool reduces rework and helps keep consistency in different diagrams. 

\begin{figure}[htb]
    \centering
    \includegraphics[width=1\linewidth]{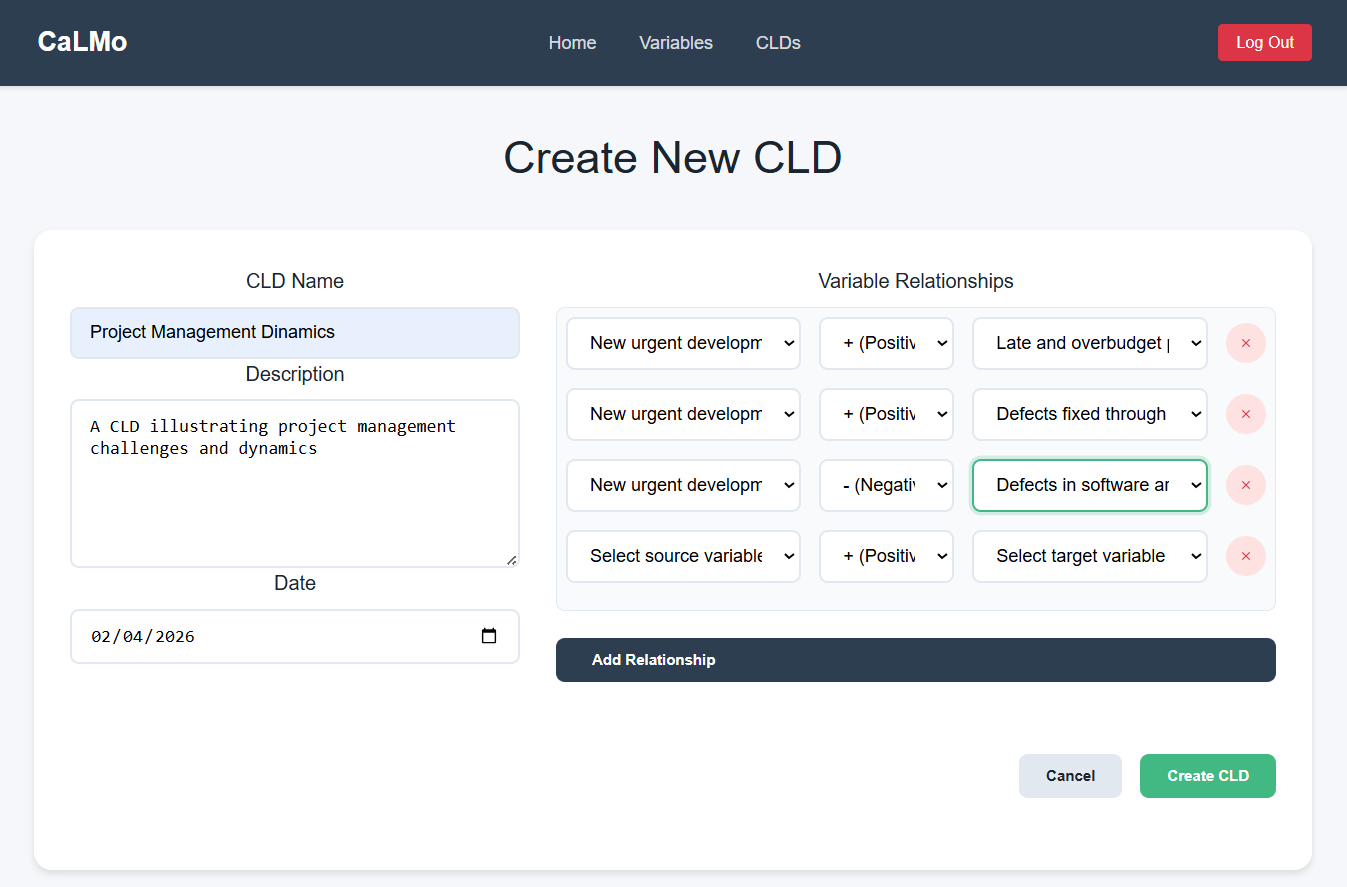}
    \caption{Relationship and CLD creation.}
    \label{fig:createCLD}
\end{figure}

Following the creation of variables, the user can create CLDs using the previously created variables. In the \textit{Create New CLD} page (Figure~\ref{fig:createCLD}) -- accessed from the homepage via the \textit{Create New} button  -- the user must identify the CLD to be created by providing its name and an optional description to help distinguish between multiple CLDs. The tool also records the CLD creation date, editable by the user. The user must, thus, select the variables to be added to the diagram and identify the relationships between them by indicating the source and target variables and the type of relationship (positive or negative). CaLMo checks the consistency of the informed relationships and prevents the user from making mistakes (e.g., contradictory polarities or circular references between variables). For example, in conformance with the integrity rule IR03 (see Table \ref{tab:business-rules}), if a relationship \textit{R1} connects the variables \textit{a} (source) and \textit{b} (target), and \textit{R1} is a \textit{positive} relationship, then there cannot exist a \textit{negative} relationship  \textit{R2} connecting the variables \textit{a} (source) and \textit{b} (target) in the same CLD.
    
\begin{figure}[htb]
    \centering
    \includegraphics[width=1\linewidth]{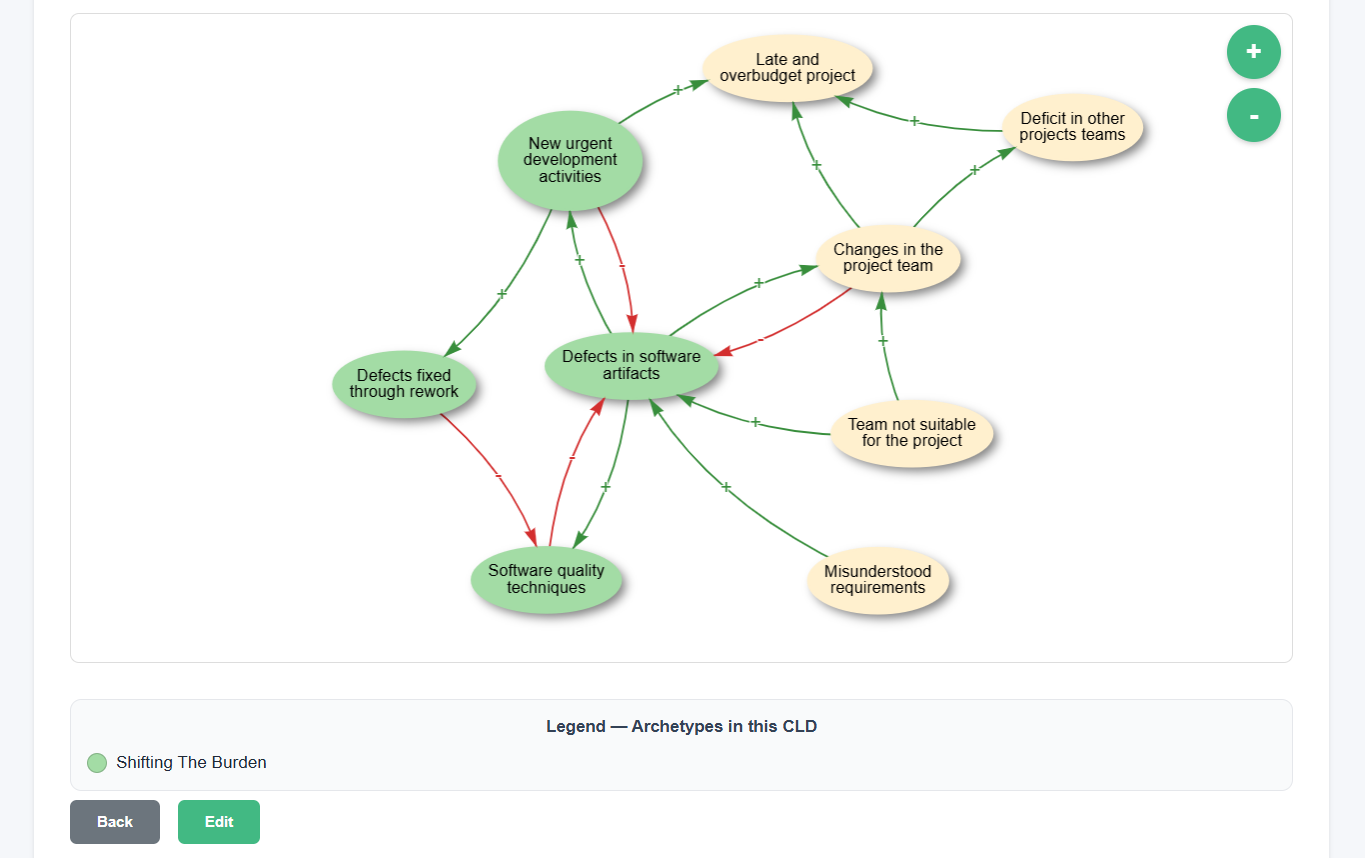}
    \caption{Generated CLD containing the \textit{Shifting the Burden} archetype.}
    \label{fig:cldCreated}
\end{figure}

Once the user defines the desired variables and causal relationships, CaLMo creates the corresponding CLD, stores it in the user's CLD library, and displays it to the user. Figure~\ref{fig:cldCreated} shows the CLD generated for the illustrative scenario (see Section \ref{sec:illustrativeAppScenario}). For each detected archetype, the tool assigns a unique node color and indicates it in the \textit{Legend — Archetypes in this CLD} area (below the diagram). If CaLMo detects no archetypes in the CLD, the legend area switches to a warning message to inform the user that no behavior pattern was identified in the CLD. In the example of Figure~\ref{fig:cldCreated}, nodes (variables) that belong to the \textit{Shifting the Burden} archetype are rendered in green and the legend displays a green marker informing that. The remaining variables appear in a neutral yellow tone. Positive relationships are represented by green arrows and negative relationships by red arrows, making polarity visually explicit. Users can customize the CLD by repositioning nodes to improve layout clarity.

\begin{figure}[htb]
    \centering
    \includegraphics[width=1\linewidth]{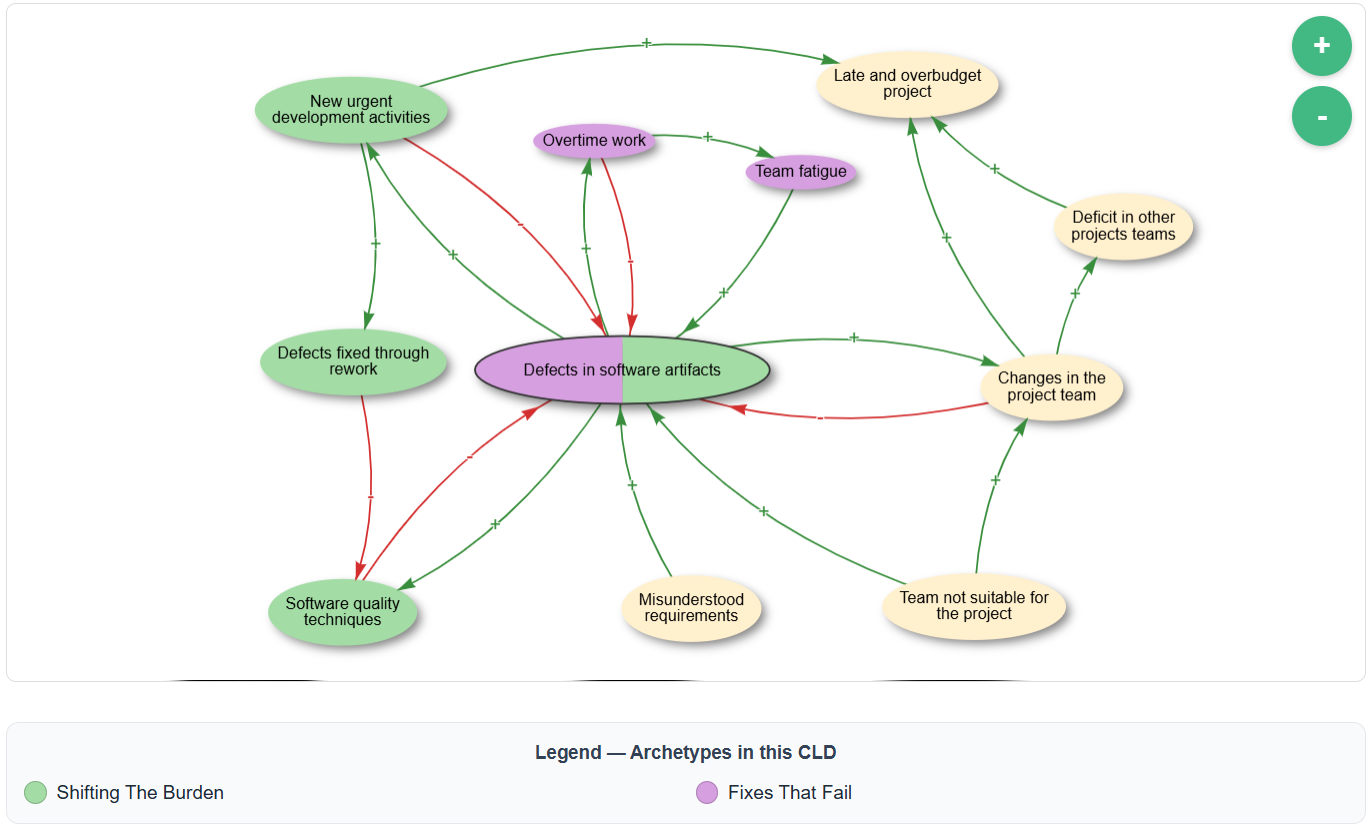}
    \caption{CLD with overlapping archetypes.}
    \label{fig:stb_ftf_cld}
\end{figure}

When a variable is part of more than one archetype, CaLMo applies the color scheme simultaneously (i.e., the variable node is presented with more than one color). Figure~\ref{fig:stb_ftf_cld} illustrates a CLD in which a variable is part of \textit{Shifting the Burden} and \textit{Fixes that Fail} archetypes. Variables that belong only to \textit{Shifting the Burden} are rendered in green (e.g., \textit{New urgent development activities}, \textit{Defects fixed through rework}, \textit{Software quality techniques}), whereas those that belong only to \textit{Fixes that Fail} appear in purple (e.g., \textit{Overtime work}, \textit{Team fatigue}). The variable \textit{Defects in software artifacts} is part of both archetypes and is therefore displayed as a segmented node that combines the two colors, explicitly signaling its central role in overlapping systemic structures. The legend below the diagram shows a green marker for \textit{Shifting the Burden} and a purple marker for \textit{Fixes That Fail}, allowing users to quickly relate each color (and each node segment) to the corresponding archetype instance.

\begin{figure}[htb]
    \centering
    \includegraphics[width=0.9\linewidth]{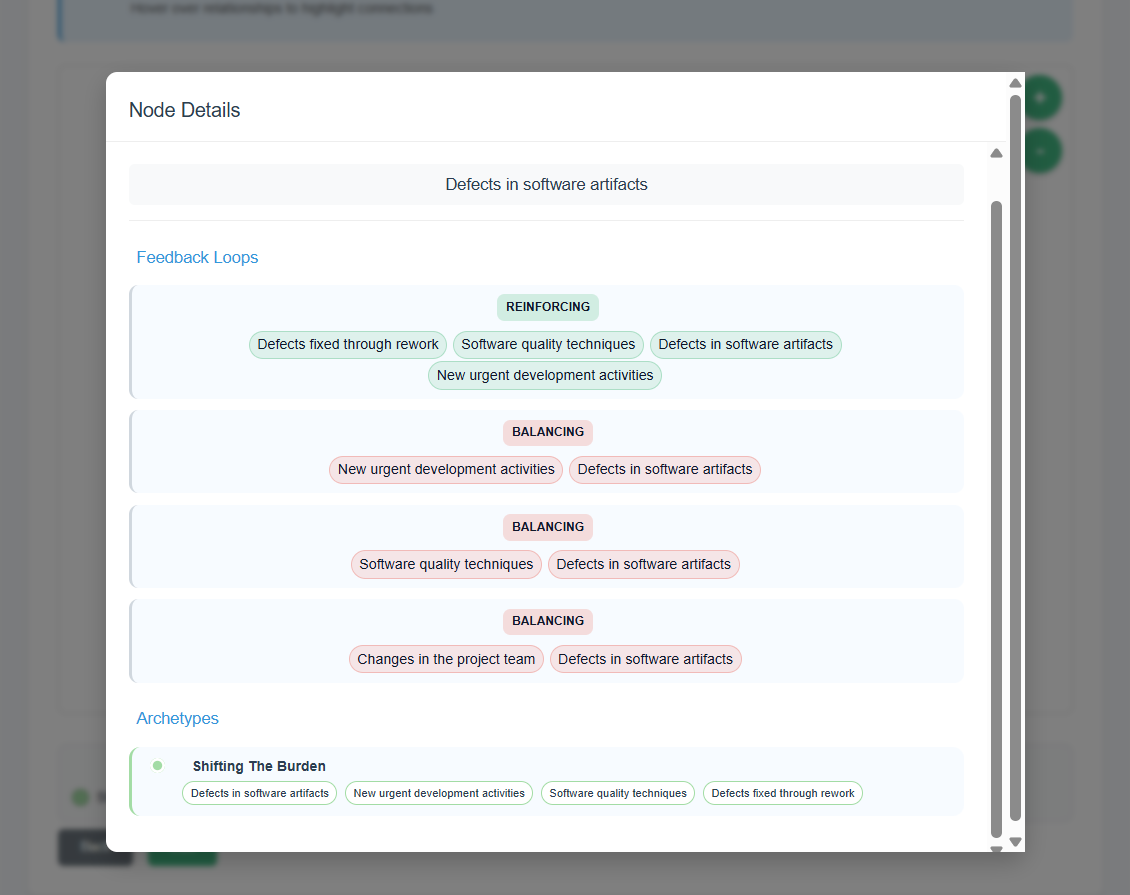}
    \caption{CLD elements detail.}
    \label{fig:varDetails}
\end{figure}

CaLMo has analytical capabilities that extend beyond visualization. In a CLD, by clicking on variables, loops, or archetypes, the user accesses details about them, which can help analyze the CLD and understand the behaviors it represents. For example, when the user clicks a variable that is part of at least one feedback loop or archetype, the tool shows the variable details view (Figure~\ref{fig:varDetails}), illustrated for \textit{Defects in software artifacts} from Figure~\ref{fig:cldCreated}, listing the reinforcing and balancing loops and the archetype instances that include the selected variable, together with the variables that compose each structure. This allows, for example, inspecting central variables with many relationships -- such as \textit{Defects in software artifacts} in the illustrative scenario -- and seeing at a glance which feedback structures and archetypes they participate in and how they connect to the rest of the system.

\begin{figure}[!htb]
    \centering
    \includegraphics[width=1\linewidth]{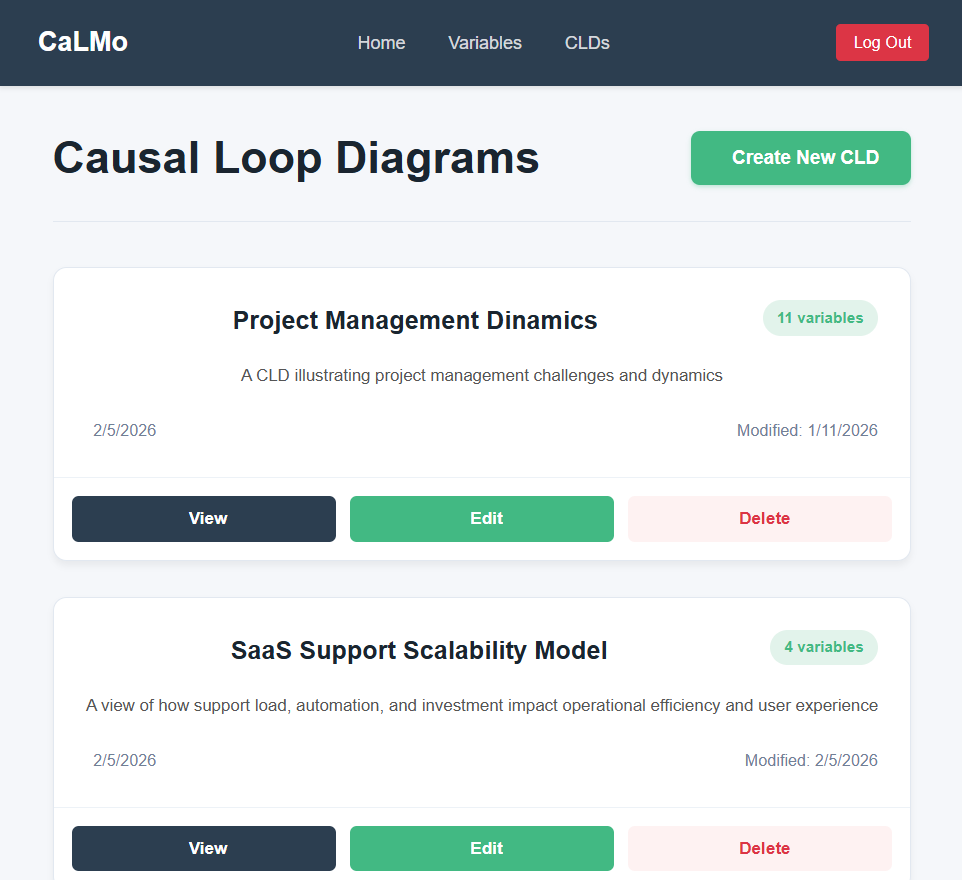}
    \caption{CLD library (stored CLDs and available actions).}
    \label{fig:cldList}
\end{figure}

\begin{figure}[!htb]
    \centering
    \includegraphics[width=1\linewidth]{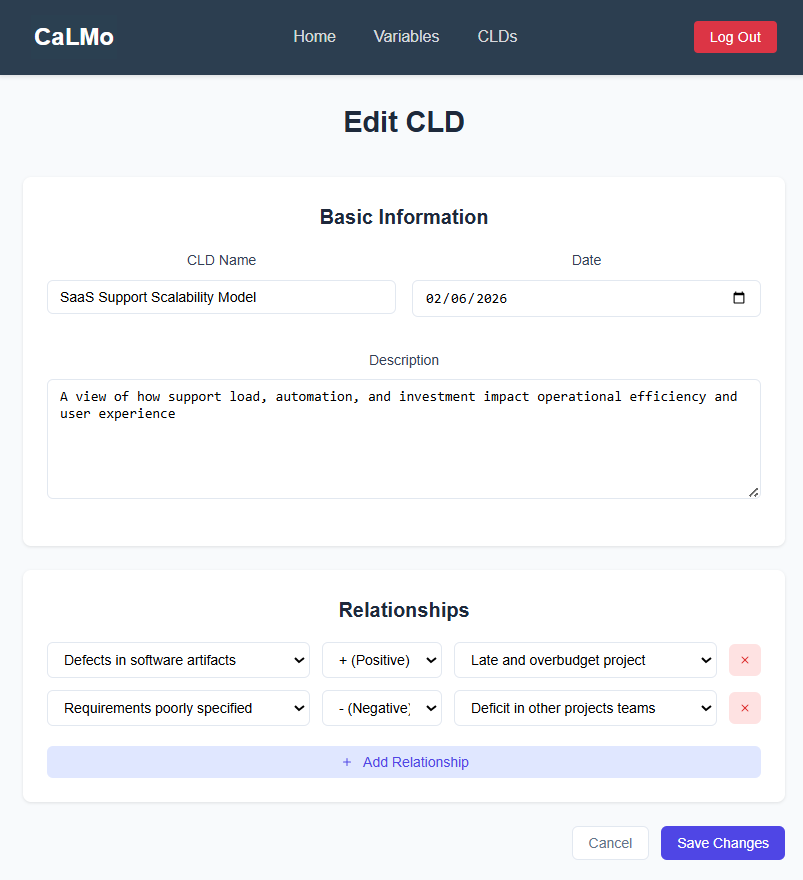}
    \caption{Editing an existing CLD.}
    \label{fig:editCLD}
\end{figure}

All created variables, relationships, and CLDs persist in CaLMo's repository, which organizes CLDs for easier access and management (Figure~\ref{fig:cldList}). From this CLD library, users can view, edit, or delete a CLD, as well as create new ones. A user only has access to the CLDs and variables created by them. In this way, a user does not interfere with variables and CLDs created by others. By selecting \textit{Edit}, the user is taken to the \textit{Edit CLD} view (Figure~\ref{fig:editCLD}), where they can update the CLD’s basic information (name, description, and date) and iteratively refine its causal structure by adding, removing, or modifying relationships, including their source, target, and polarity. This functionality supports maintaining and evolving CLDs over time.

\begin{figure}[!htb]
    \centering
    \includegraphics[width=1\linewidth]{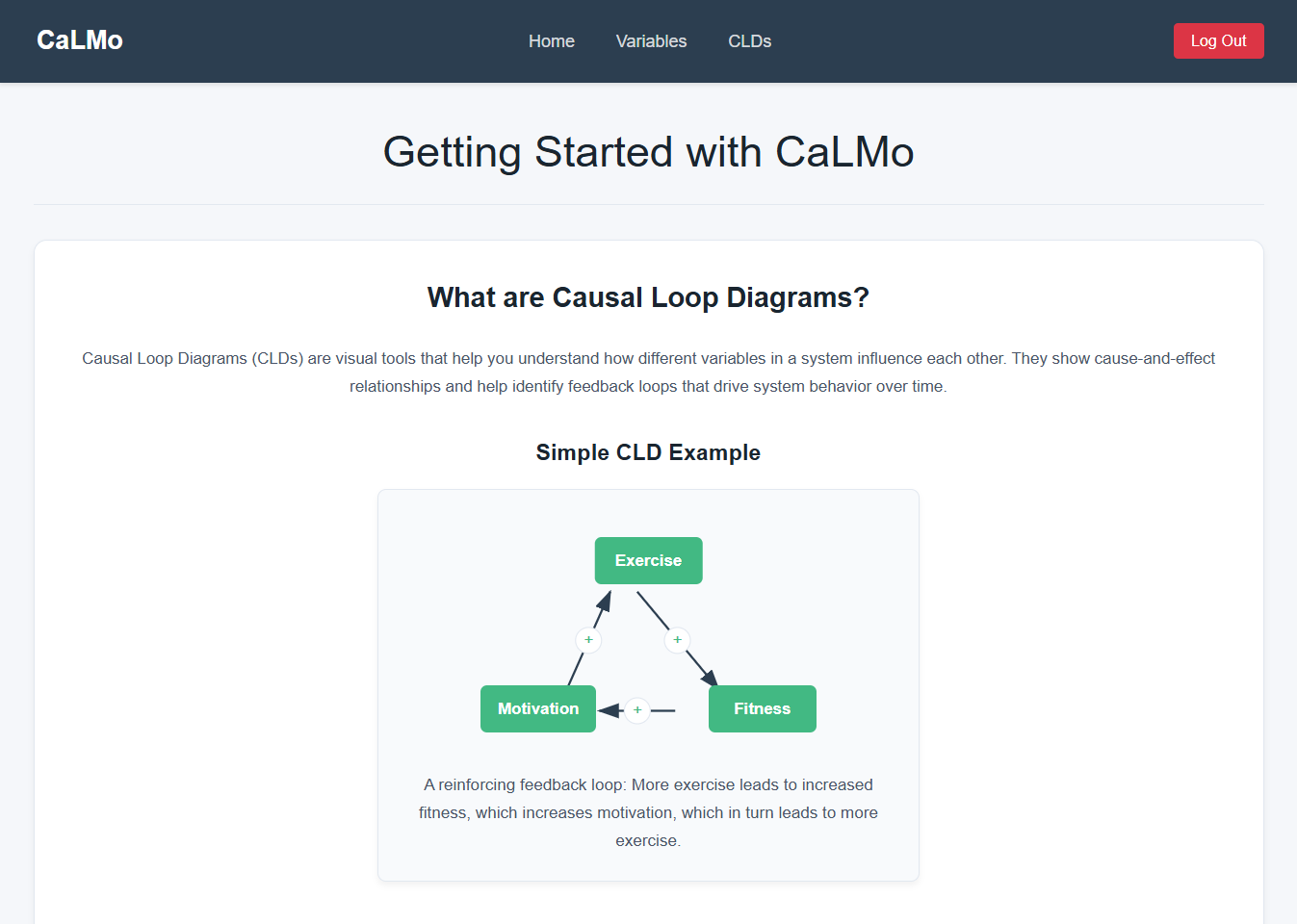}
    \caption{\textit{Getting Started} page.}
    \label{fig:help}
\end{figure}

Finally, CaLMo includes a \textit{Getting Started} page (Figure~\ref{fig:help}) that acts as an onboarding guide, combining conceptual explanations of CLD elements with step-by-step guidance. It briefly introduces CLDs, presents a simple example, and summarizes the main concepts used in the tool (variables, causal links and polarity, feedback loops, and archetypes). The page also outlines the recommended workflow for creating and analyzing CLDs in CaLMo, supporting the user during the modeling process, especially for those who are using the tool for the first time or are not very familiar with CLDs.

\section{Evaluating CaLMo in Practice}
\label{sec:evaluation}

To evaluate the use of CaLMo in a practical setting, we conducted a study in a software organization. A participative case study was selected as the research method because one researcher works at the organization and participated in the process being observed \citep{Baskerville}. The study was carried out at Organization C (its name is omitted for anonymity), a Brazilian software house that develops customized software solutions and e-commerce platforms. It has over fifteen years of existence and currently has twenty two employees. 

In Organization C, there is a Support area in charge of answering the users' demands concerning the existing systems. Users' requests are submitted through a ticketing system and are initially filtered by the team leader. The team leader assigns each ticket to a team member (a developer) based on the complexity of the request and the current workload of each developer, considering both the number and the complexity of the tickets already in their queue. The developers are responsible for implementing the requested changes. These changes include, for example,  improvements to existing systems, implementation of new functionalities, and correction of defects caused by technological depreciation (e.g., updates to programming language versions). The Support team has faced problems due to the high volume of opened tickets and difficulties in meeting expected deadlines. Considering this context, the researcher proposed the team to use CLDs to better understand the scenario and support the identification of corrective and improvement actions.

\subsection{Study Design}
\label{sec:study_design}
The study's \textbf{goal} was to evaluate whether CaLMo is useful and whether its use is feasible in an SE context. Aligned with this goal, we defined the following \textbf{research questions:} \textit{(RQ1) }\textit{Does CaLMo help the user model and analyze CLD}\textit{?} and \textit{(RQ2) Is CaLMo perceived as a useful and easy-to-use tool by its users?}.

\begin{figure}[htb]
    \centering
    \includegraphics[width=1\linewidth]{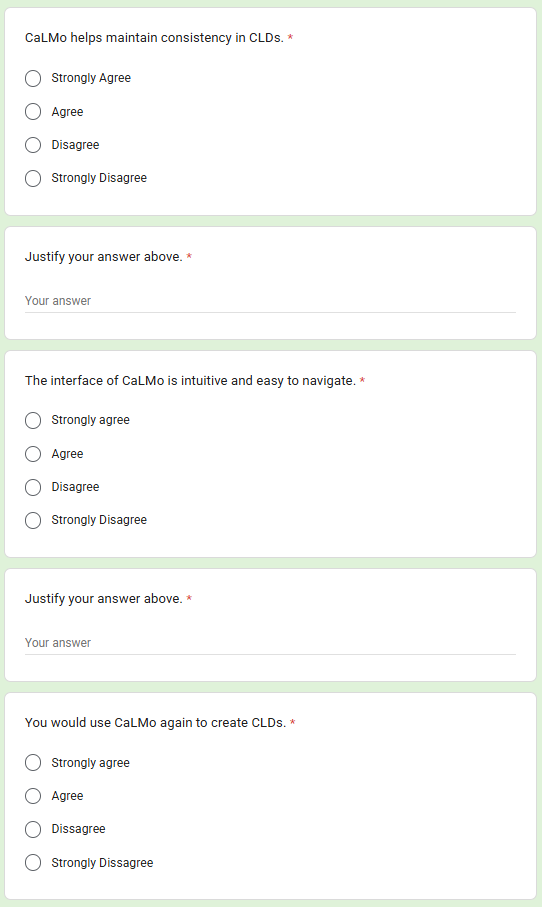}
    \caption{Fragment of the questionnaire.}
    \label{fig:form}
\end{figure}

The \textbf{instruments} used in the study consisted of (i) slides containing introductory content about CLD and an exercise, and (ii) a form created in Google Forms to collect the participants' perceptions. The form includes a consent term for participation in the study, a section designed to characterize the participant (containing seven closed questions), and a section to collect feedback about CaLMo. This second section includes eight closed questions related to the research questions (for each of them, the participant is asked to justify their answer) and an open-ended question for the participants to provide general comments and suggestions. In the closed questions, we used a scale based on the Likert scale but excluded the neutral option for the participant take a clear position. A fragment of the questionnaire is presented in Figure~\ref{fig:form}.

The study’s \textbf{participants} are members of the Support team responsible for supporting users by addressing software-related incidents and proposing improvements to the system.

\begin{figure}[htb]
    \centering
    \includegraphics[width=1\linewidth]{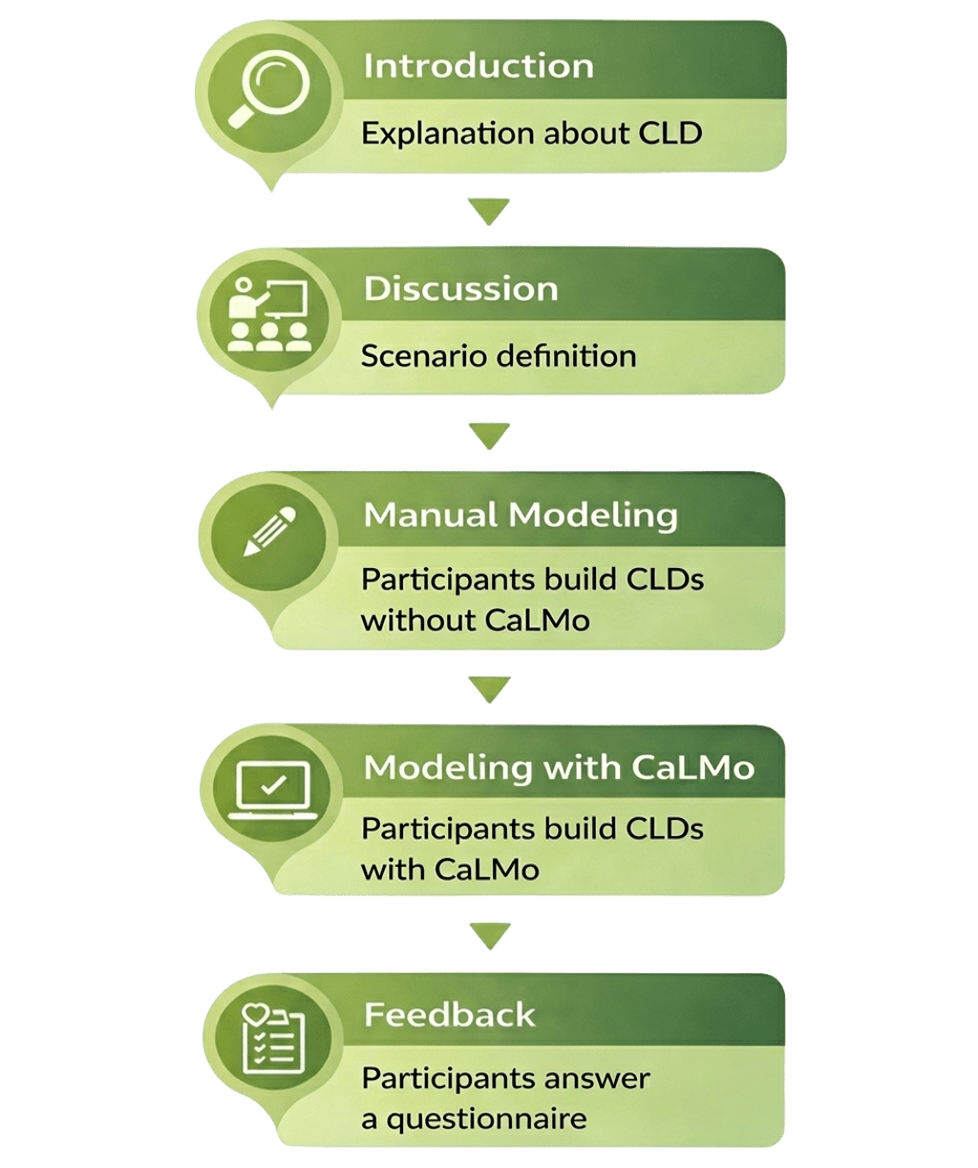}
    \caption{Overview of the procedure adopted in the study.}
    \label{fig:casestudy_steps}
\end{figure}

The \textbf{procedure} followed in the study consisted of five steps (Figure~\ref{fig:casestudy_steps}): (i) using the slides, the researcher made a brief presentation about CLD concepts (e.g., variables, relationships, feedback loops, archetypes) and how to build a CLD, and, thus, built a CLD for an illustrative scenario together the participants to exercise knowledge provided in the slides; (ii) the researcher conducted a discussion session with the participants to delimit the organization scenario to apply CLDs; (iii) based on the discussed information, the participants built CLDs manually; then, (iv) they used CaLMo to create CLDs and, after that, were asked to reflect on the differences of building them manually and using CaLMo; (v) finally, the participants answered the questionnaire providing their feedback about CaLMo.

Next, we summarize the main results. The study protocol, used questionnaire, and collected data are available in the study package \citep{borges-casestudy-package-2026}.

\subsection{Study Execution and Results}
\label{sec:study_exec_and_results}

The study was performed between December 2025 and January 2026 and involved three participants (hereafter referred to as P1, P2, and P3). The researcher followed the procedure described in Section \ref{sec:study_design} and started with an introductory presentation about CLD. In step (ii), the discussion included explanations about the routines, reports of software-related incidents, and improvement requests the team should meet. To initiate the discussion, the researcher asked questions such as: \textit{What is the routine of the support team?}, \textit{What are the main tasks you perform?}, \textit{Which problems have you faced?}. After the discussion, the team delimited and described the scenario to be addressed. The scenario is briefly described below:

\begin{tcolorbox}[breakable]
Situations of unplanned service unavailability affect the daily work of the Support team.  When a service developed by the organization becomes unavailable for its users (e.g., a system is offline) and the development team responsible for that service does not proactively detect this unavailability, the issue is identified only after the user reports it to the Support area. This situation leads to an increase in the volume of phone calls and the number of support tickets opened, as multiple users report the same incident or seek information about the service disruption.

\vspace{0.5em}

The increase in support demand overloads the Support team, which is forced to dedicate more time to handling emergency incidents. As a consequence, delays occur in the execution of other previously planned activities, such as the improvement of functionalities in already contracted services. These delays generate additional interactions with users, who inquire about or demand the delivery of those requested improvements, further increasing the volume of calls and opened tickets.

\vspace{0.5em}

As delays accumulate, pressure to meet deadlines increases, especially in cases where it is not possible to renegotiate the agreed delivery dates. In such cases, users tend to escalate the issue, intensifying the flow of calls directed to the organization's management level.
\end{tcolorbox}

\begin{figure}[h]
    \centering
    \includegraphics[width=1\linewidth]{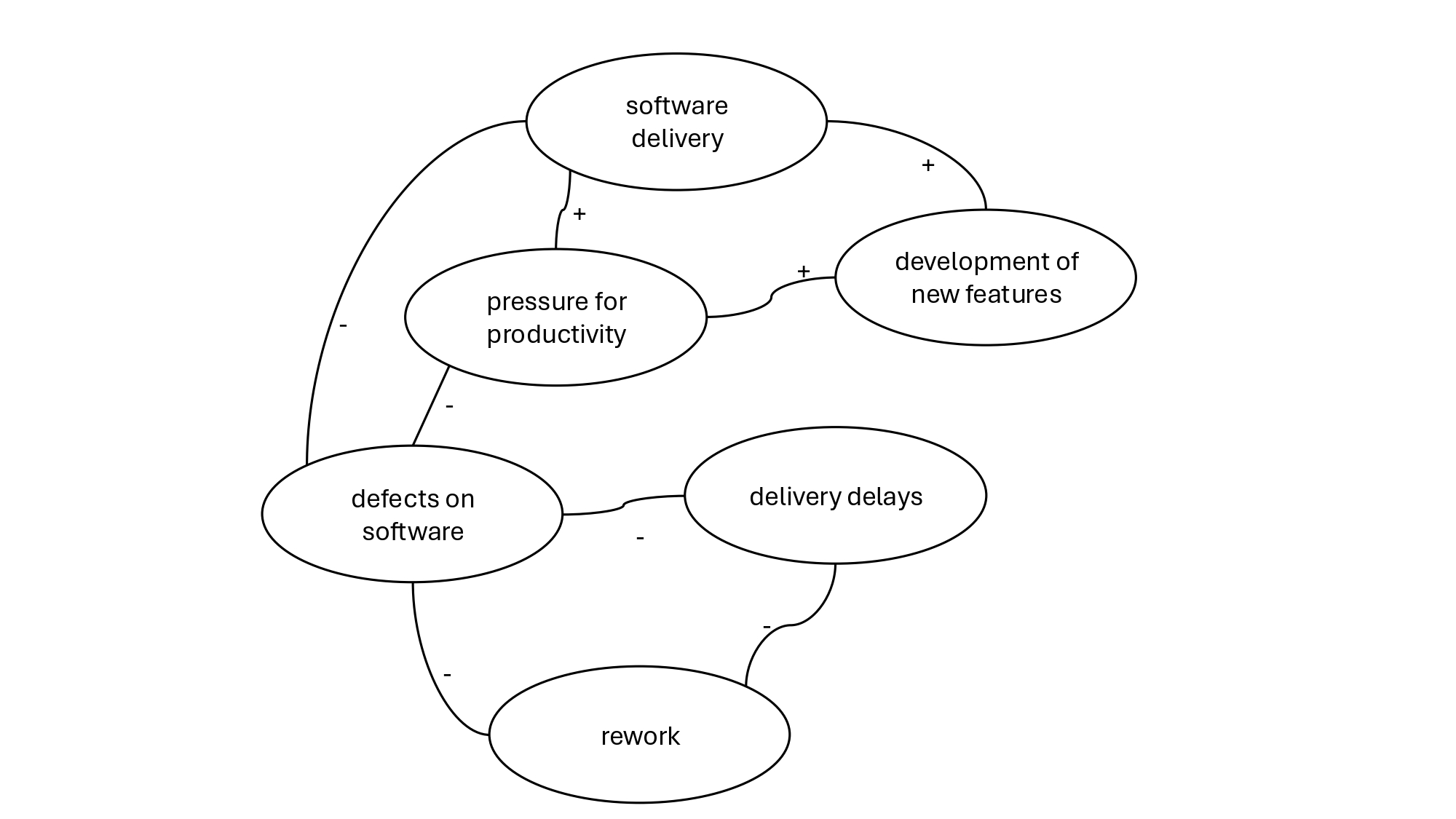}
    \caption{CLD created by participant P2 without supporting tool.}
    \label{fig:cld-digitalizado-av2}
\end{figure}

Considering the scenario, each participant built a CLD manually (step iii). The CLDs produced by the participants had many similarities but also differences. Differences do not necessarily represent an error/problem because different modelers can model the same scenario in different ways. Thus, some differences were just modeling variations. Others, in turn, were incomplete or mistaken representations. For example, Figure~\ref{fig:cld-digitalizado-av2} illustrates a CLD produced by P2 -- we reproduced in the figure the diagram created manually by P2, translating it to English. As observed in the figure, the relationships do not have direction. As a result, it is not possible to determine which variable influences the other, that is, which one acts as the source and which one as the target. Consequently, it prevents the identification of feedback loops and archetypes and may lead to incorrect decisions. Other problems were also observed in the manually created diagrams, such as relationships without polarity.

In step (iv), the participants built CLDs using CaLMo. The CLDs produced using the tool differed in several aspects from those created manually. The modeling mistakes observed in the manual CLDs (e.g., those mentioned above) did not appear in the CLDs built with the tool. When participant P2 reproduced the same scenario using CaLMo to create the CLD, the tool required the explicit definition of causal relationships direction (source and target) for each variable, as well as the indication of the corresponding polarity. This helped the participant to think more about the scenario to be modeled, mitigated modeling errors and supported the creation of a correct and consistent CLD. As the CLD was properly defined, an instance of the archetype Limits to Success, which had not been noted in the manual CLD, arose and was highlighted in the CLD generated using CaLMo.

\begin{figure}
    \centering
    \includegraphics[width=1\linewidth]{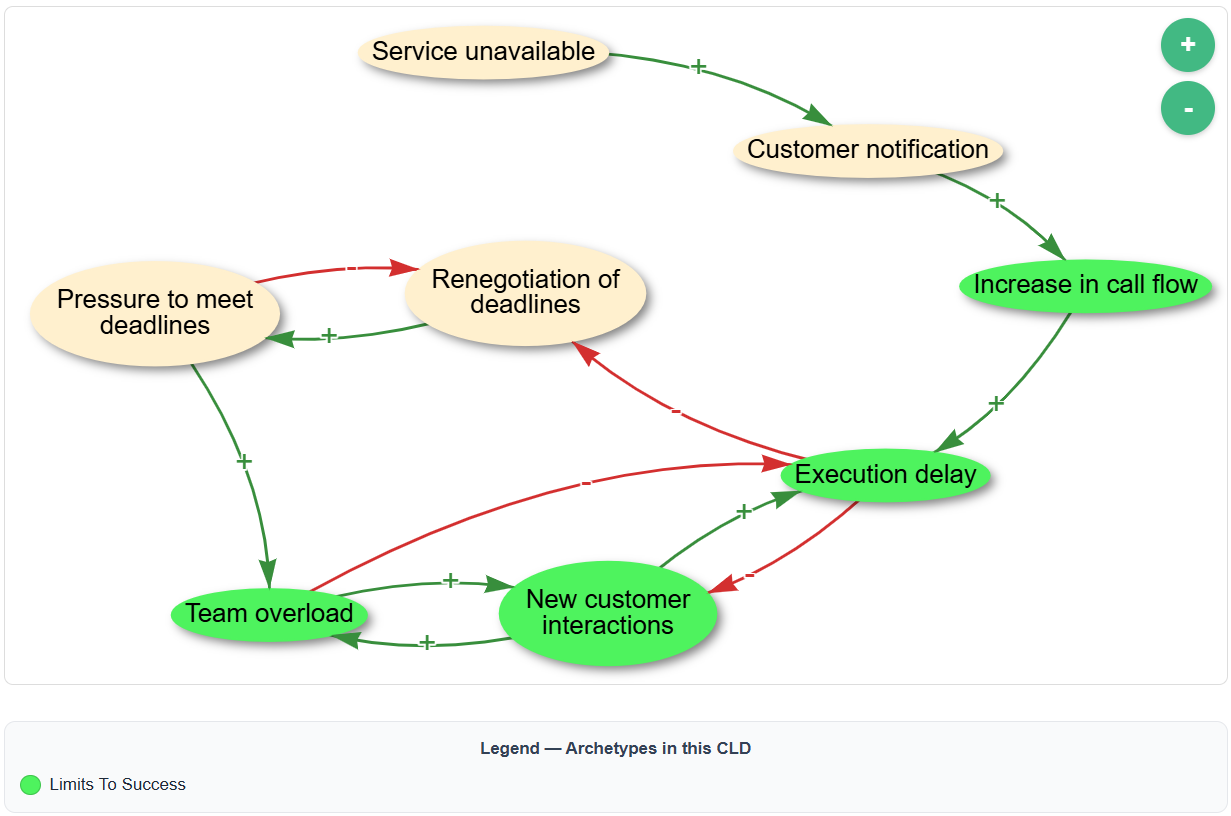}
    \caption{CLD created by participant P2 using CaLMo.}
    \label{fig:CLD-p2}
\end{figure}

Figure~\ref{fig:CLD-p2} presents the CLD developed by participant P2 using CaLMo during the study. The instance of the \textit{Limits to Success} archetype is highlighted in green. Structurally, there is a reinforcing loop involving \textit{Team overload} and \textit{New customer interactions}: as new customer interactions increase, team overload grows, which tends to generate more execution delays and, consequently, additional customer interactions. In parallel, there is a balancing loop that includes \textit{Execution delay} and shares the variable \textit{New customer interactions} with the other loop: growing delays reduce the team’s effective capacity to handle new interactions, which counteracts further growth in demand. In this loop, \textit{New customer interactions} corresponds to the performance variable in the canonical structure of the archetype, \textit{Team overload}  represents the operational manifestation of efforts, and \textit{Execution delay} represents the limiting action, while \textit{Increase in call flow} represents the underlying constraint that drives the limiting action. Together, these relationships conform to the classical \textit{Limits to Success} pattern, indicating that simply pushing for more service (e.g., handling more calls) is insufficient. Structural interventions that relieve team overload or reduce incoming demand are required to sustainably improve system performance.

After building CLDs using CaLMo, in step (v), the participants answered the questionnaire. Next, we summarize the results. The collected data is available in the study package \citep{borges-casestudy-package-2026}.

Concerning the participants’ \textbf{profiles}, two participants have a completed bachelor’s degree in Information Systems (IS), while one is currently studying for the same degree. Two participants have been in their current roles for between two and five years, while one has more than ten years of experience in the organization. Two participants work as support team analysts (they receive software-related demands, analyze them, and implement the required changes), and the most experienced participant works as the team coordinator (responsible for assigning the demands to the team members and monitoring the tasks). Two participants reported having low knowledge of CLD, mainly acquired through self-study using books, videos, or similar materials, while one participant reported having no prior knowledge or experience with these concepts. Table~\ref{tab:participants_profile} summarizes the participants’ characteristics.

\begin{table*}[t]
    \centering
    \caption{Summary of the study participants' profiles}
    \label{tab:participants_profile}
    \small
    \setlength{\tabcolsep}{5pt}
    \renewcommand{\arraystretch}{1.1}
    \begin{tabular}{l l l l l}
    \hline\hline
    \textbf{Participant} & \textbf{Education} & \textbf{Time in role} & \textbf{Role} & \textbf{ST/CLD knowledge} \\
    \hline
    P1 & Bachelor's degree (IS)& $<$ 5 years & Support analyst & Low (self-study) \\
    P2 & IS undergraduate student& $<$ 5 years & Support analyst & Low (self-study) \\
    P3 & Bachelor's degree (IS)& $>$ 10 years & Team Leader& None \\
    \hline\hline
    \end{tabular}
\end{table*}

The participants were first asked about \textbf{causal relationships}. All participants agreed that, in their perception, CaLMo helped accurately represent causal relationships between variables and assign polarity. P1 highlighted that he found it easy to register variables and relate them to create the CLDs. When asked about \textbf{feedback loops} (balancing and reinforcing) and \textbf{archetypes}, all participants agreed that CaLMo helped identify them. P2 emphasized that ``\textit{CaLMo helps identify archetypes by better organizing the relationships among system variables}'', and P1 added that ``\textit{it highlights the archetypes using different colors}''. 

Regarding \textbf{CLD quality}, all participants agreed that CaLMo helped reduce modeling errors. P2 stated that \textit{``the tool helps structure the model more clearly, reducing common errors during the creation of CLDs''}. All participants also agreed that CaLMo supported maintaining \textbf{consistency} throughout the modeling process and among different CLDs. They pointed out that the tool helped preserve coherence among diagrams and prevented modeling inconsistencies, as stated by P2: \textit{``CaLMo contributes to maintaining consistency between the elements of the diagram, avoiding inconsistencies in the models''}. 

When asked about the \textbf{user interface}, all participants agreed that it is intuitive and easy to navigate. P1 pointed out that  ``\textit{the interface is objective''} and P2 commented that \textit{``the interface is simple and intuitive, making its use easy even for beginner users''}. 

All participants stated that they would \textbf{use} CaLMo again and \textbf{recommend} it to other people, with P2 emphasizing that \textit{``CaLMo can help others develop CLDs in a more organized and efficient way''}.

Finally, regarding \textbf{suggestions for improvement}, participants highlighted opportunities to enhance CaLMo. P1 suggested allowing variables to be grouped, so that the interface does not become cluttered when the tool is used to create additional CLDs. P2 suggested adding more practical examples and tutorials to facilitate learning for beginner users.

\subsection{Results Interpretation}

By analyzing the CLDs produced by the study's participants, we noted that the CLDs built using CaLMo had better quality, being more structurally consistent and complete than those built manually. The manually built CLDs presented several issues, suggesting that manually drawing CLDs depends more heavily on the modeler's knowledge and is more susceptible to errors. Since CaLMo enforces the explicit specification of causal direction and polarity, it can help prevent issues such as missing directions or polarity assignments and reduce modeling errors. Moreover, by supporting modelers in addressing modeling concerns, the tool can enable them to give more attention to the phenomenon being modeled. 

When comparing Figure \ref{fig:cld-digitalizado-av2} (CLD produced manually) with Figure \ref{fig:CLD-p2} (CLD developed using CaLMo), it is possible to note that CaLMo helped the participant produce a better diagram. The tool supported the correction of modeling inconsistencies observed in the manual CLD, resulting in the identification of an instance of an archetype, and, thus, enabling the modeler to analyze a behavior pattern and discuss possible intervention actions. After CaLMo identified an instance of the \textit{Limits to Success} archetype, the team analyzed the diagram and identified improvement points related to delays in ticket development (e.g., new requests or software improvements), caused by an overloaded team. The CLD built using CaLMo helped the team leader make explicit to the organization management the need to hire new developers for the Support team to fulfill expectations.  

The results discussed above suggest that CaLMo can help users model and analyze CLDs (\textit{RQ1}). They are corroborated by the participants' perceptions, who found that CaLMo helped identify causal relations, feedback loops and archetypes, maintain consistency in CLDs, and reduce modeling errors. The visual organization of variables and the use of colors to highlight archetypes were perceived as especially helpful in understanding the structures and interactions among variables. These features supported participants in reflecting on the modeled scenario and recognizing structural limitations that would not be addressed by simply increasing effort.

Additionally, the participants considered CaLMo's interface intuitive and easy to use. All participants stated that they would use CaLMo again and recommend it to other users, which indicates a positive overall evaluation of the tool, providing preliminary evidence that CaLMo is useful and easy to use (\textit{RQ2}).

In conclusion, based on the participants’ perceptions and the analysis of the CLDs they created, CaLMo can be considered a promising tool. The findings suggest that CaLMo has potential usefulness and is easy to use, especially for individuals with limited or no prior experience (most participants reported low familiarity with CLDs).

\subsection{Threats to Validity}

The validity of the study relates to the trustworthiness of its results. Like any study, this one is subject to potential threats that should be considered when interpreting the findings. This section discusses such threats according to the classification proposed by \citet{runeson2012case}.

Regarding \textit{construct validity}, which is related to the constructs involved in the study, a potential threat is associated with the participants’ understanding of CLD concepts. Differences in participants’ levels of familiarity with ST and CLD notations may lead to different interpretations of variables, causal relationships, feedback loops and archetypes. To mitigate this threat, an introductory explanation of the fundamental CLD concepts and how to use CaLMo was provided before the execution of the activities, along with an illustrative example. Nevertheless, it is acknowledged that variations in conceptual interpretation may still influence the results.  

Regarding \textit{internal validity}, which is related to the relationship between the obtained results and the applied treatment, the time available to carry out the activities and to answer the questionnaire may have influenced the results. Initially, a limited period was defined for participants to build the CLD and answer the questionnaire. During the study, the researcher observed that some participants required more time to become familiar with CLD concepts and start building the CLD than others. In order not to affect these participants negatively, we adjusted the planned time so that all participants would be able to build CLDs and answer the questionnaire. This adjustment ensured that all participants had sufficient time to adequately perform the proposed activities.  Another threat refers to the fact that the participants used CaLMo to build CLDs for the same scenario they had modeled manually. Building the CLDs manually first and use the tool later may have facilitated the use of the tool, potentially influencing the observed results. In future studies, this threat could be mitigated by counterbalancing the order of activities (manual-first vs. tool-first), considering different scenarios or using separate groups.

The researcher's participation in the study is also a threat. The researcher actively supported participants during learning (CLD concepts and CaLMo) and discussion, which was necessary to ensure sufficient context. To mitigate bias, structured instructional materials were used, interactions followed a predefined script, and the same explanations and support level were consistently provided to all participants. Nevertheless, the researcher's close involvement may have influenced participants’ perceptions and responses, potentially leading to more favorable assessments.

Regarding \textit{external validity}, which concerns the extent to which the results can be generalized, the small number of participants and the participative nature of the study represent potential threats. The study involved a limited number of participants with similar backgrounds and limited prior experience with CLDs, which restricts the generalization of the findings to extensive or more diverse professional contexts. In addition, the evaluation was conducted using a single scenario, which limits the results to other domains or problem settings. 

Finally, with respect to \textit{reliability validity}, which refers to the extent to which data and analysis depend on a specific researcher, the main threat is that data analysis was performed by the authors. To mitigate this threat, the analysis was conducted by the first and second authors and reviewed by the fifth author. Discussions were carried out until a consensus. The participation of one researcher in the study (as discussed above) should also be considered a threat to reliability validity. 

In summary, considering the identified threats to validity, the results of this study should be interpreted as initial results. The findings provide initial insights into the use of CaLMo in the context of SE, and the generalization of these results is limited by the small number of participants, the single organizational context, and the subjective nature of part of the collected evidence. Therefore, the results should not be considered conclusive, but initial evidence regarding the applicability and perceived usefulness of CaLMo.

\section{Implications}
\label{sec:discussion}

As noted by \cite{FirstStep_paulo}, one of the main challenges faced in the reported case study was the development of CLDs, which required knowledge of CLD and demanded effort to create the diagrams without the support of a proper computational tool. In our systematic mapping study, we also identified this limitation in other studies \citep{sbes_Unveiling_Julia}. CaLMo addresses this challenge by providing an interface and guidance that help users create CLDs, even when they are novices in ST. The tool allows users to define variables and establish relationships with visual support and prevents common modeling mistakes by enforcing integrity rules -- for example, it prohibits self-referential variables and assigning multiple polarities to the same causal link.

Another advantage of CaLMo is its capability to automatically generate CLDs from the informed variables and relationships. As shown in Figure~\ref{fig:cldCreated}, the resulting diagram closely mirrors the CLD presented in Figure~\ref{fig:cld-shifttheburdenPaulo}, built using the draw components of a presentation editor. This automation not only streamlines the modeling process but also reduces the risk of human error, such as conflicting links, inconsistent labeling or missing components (e.g., polarity assignments and relationship direction). Moreover, given that the tool automatically generates the CLD, the user can analyze the resulting diagram and, when changes are necessary, update the underlying data (i.e., variables and relationships), and CaLMo then regenerates the CLD accordingly. This workflow supports iterative refinement of tentative or partial CLDs, as users can evolve the model by editing its representation rather than manually redrawing the diagram.

CaLMo also supports the identification of reinforcing and balancing feedback loops and archetypes based on the CLD structure. Instead of requiring users to manually trace these patterns on the diagram, the tool computes them automatically and, when the user clicks a variable that participates in at least one loop or archetype, CaLMo presents a node-details (variable) view listing the corresponding structures together with the variables that compose each one. Additionally, archetypes are highlighted in the CLD using distinct node colors (plus a color legend), segmented nodes for variables that are part of multiple archetypes, helping users reason about system behavior without requiring deep prior expertise in pattern identification.

A distinguishing feature of CaLMo is the separation between variable creation and CLD construction. Variables are defined independently and, thus, can be reused across multiple diagrams. This approach supports consistency and scalability in modeling, as users can maintain a unified set of system elements while exploring different causal structures, scenarios, and contexts. Additionally, because variables are managed outside individual CLDs, any updates to a variable’s attributes, such as name or description, are automatically reflected across all diagrams in which it appears, reducing redundancy and rework and minimizing the risk of inconsistencies during iterative modeling processes.

Given its characteristics, we believe that CaLMo has the potential to be used in settings where software teams need to reason about recurring software engineering problems, regardless its expertise level in ST or CLD modeling. In such contexts, CaLMo can support activities such as causal analysis, process improvement discussions, requirements-related analysis, and the exploration of organizational bottlenecks or recurring incidents.

The results from the study carried out in Organization C corroborate these observations and provide initial indication that CaLMo can lower the entry barrier for the use of CLD in SE, particularly in contexts where teams are interested in adopting systemic perspectives but lack specialized modeling expertise. CaLMo also has the potential to be used in educational environments to support teaching CLD and its application in the SE and other domains. For researchers, this study reveals opportunities to investigate the use of CLD in SE and provide theoretical and practical advances, including aspects related to CLD quality, automation, ST-based approaches, and experimental evaluations of ST-based interventions in software organizations.

\section{Related Work}
\label{sec:tool-comparison}

As discussed in Section~\ref{sec:intro}, several tools can be used to draw CLD or similar diagrams, including general-purpose modeling (e.g., Visual Paradigm, draw.io) and online whiteboard tools that provide CLD shapes or templates (e.g., Miro, Creately, EdrawMax, FigJam). There are also web-based tools that explicitly advertise support for causal maps (e.g., Kumu, causal-loops.com, Loopy). Additionally, the literature reports LoopX~\citep{schoenberg2019}, a prototype that generates CLDs from XMILE models for simulation-oriented analysis, and CLD-Explorer~\citep{bernasconi2025cld}, a web-based prototype focused on exploring existing CLDs through automated feedback-loop extraction. In this section, we compare CaLMo with these tools, focusing on the support they offer for CLD construction and analysis.

General-purpose diagramming and whiteboard tools are primarily oriented toward \emph{visual editing}. They provide flexible canvases, a rich set of shapes and connectors, and collaboration features, which make them convenient for sketching diagrams (e.g., during meetings or workshops). However, in these tools, the diagram is essentially a drawing: causal links are treated as generic connectors, polarity is usually annotated manually (if at all), and the underlying structure of the CLD is not represented as an explicit model. As a consequence, tasks such as identifying feedback loops, checking whether a loop is reinforcing or balancing, or recognizing archetype patterns remain entirely manual and depend on users' expertise and attention. Consistency issues (e.g., missing polarities, orphan variables, or self-links) are also not automatically detected.

Tools such as Kumu, causal-loops.com,  and Loopy go a step further by providing dedicated support for causal maps and network visualization. They allow users to create nodes and signed causal links, attach metadata, and explore different layouts and visual encodings. Nevertheless, these tools still treat a CLD mainly as a visual artifact: although they offer powerful visualization and navigation capabilities, they do not automatically compute feedback loops or archetypes, nor do they provide domain-specific checks for polarity assignment or modeling rules. Like in general-purpose diagramming tools, to analyze archetypes with these tools, the identification of instances and the mapping between diagram elements and archetype structures must be carried out manually by the user.

Another related tool is LoopX \citep{schoenberg2019}, which is presented in the literature as a CLD-focused prototype (with no publicly available end-user version reported). LoopX allows users to generate CLDs from system dynamics models specified in the XMILE format. Its primary focus is on supporting simulation-oriented workflows, in which CLDs are derived from pre-existing quantitative models. As a result, LoopX does not support the construction of CLDs from scratch, nor does it provide mechanisms for detecting archetypes or offering modeling guidance during diagram creation. The tool thus assumes prior expertise in CLD modeling and targets a different usage scenario than CLD construction.

Recently, \cite{bernasconi2025cld} presented CLD-Explorer, a web-based prototype, aimed at exploring CLDs through automated feedback-loop extraction and classification using graph-database queries. In practice, CLD-Explorer does not support CLD construction directly: it relies on importing an externally created diagram (via a Loopy share link) and then performs structural analysis over the imported graph. In this sense, it is similar to LoopX: both tools mainly analyze pre-existing models (instead of supporting CLD construction from scratch), and neither provides archetype identification or guidance during model building.

In contrast to these tools, CaLMo represents CLDs as explicit models and leverages this structure to provide automated analyses and dedicated inspection mechanisms. First, the tool encodes a CLD as a structured model, with explicit classes for variables, relationships (including polarity), feedback loops, and archetypes, which enables systematic processing of diagrams. Second, it automatically identifies reinforcing and balancing loops and detects instances of the eight core archetypes, directly from the CLD structure. Third, the tool provides dedicated mechanisms for inspecting these structures: the node detail view shows, for a selected variable, the loops and archetypes in which it participates and the variables that compose each one; the diagram view highlights each archetype with a distinct color and visually segments variables shared by multiple archetypes. Furthermore, CaLMo checks basic modeling rules  (e.g., meaning of polarity and causal direction in relationships, contradictory relationships in a CLD), helping reduce common mistakes and improving the quality of generated CLDs. 

In addition to offering automated support to build and analyze CLDs, CaLMo provides \emph{knowledge and guidance} to aid users who are new to ST and CLD modeling. The tool includes onboarding pages that explain core CLD concepts and a step-by-step workflow that guides the user through the steps they need to perform to create and analyze CLDs. None of the cited tools provides this support. On the other hand, CaLMo currently does not provide interoperability or collaborative editing features, which are available in several existing tools (e.g., Visual Paradigm and Miro).

Table~\ref{tab:tool_comparison} summarizes the comparison between CaLMo and other tools with respect to their support for CLD construction, analysis, and modeling guidance, as well as interoperability and collaboration support.

\begin{table*}[!htb]
    \centering
    \caption{Comparison of CaLMo with other tools.}
    \label{tab:tool_comparison}
    \small
    \setlength{\tabcolsep}{4pt}
    \renewcommand{\arraystretch}{1.1}
    \begin{tabular}{l c c c c c c c c c}
        \hline\hline
        \textbf{Tool} &
        \textbf{\begin{tabular}[c]{@{}c@{}}Devoted\\to CLD\end{tabular}} &
        \textbf{\begin{tabular}[c]{@{}c@{}}CLD\\drawing\end{tabular}} &
        \textbf{\begin{tabular}[c]{@{}c@{}}Structured\\CLD data\end{tabular}} &
        \textbf{\begin{tabular}[c]{@{}c@{}}Feedback\\loop\\detection\end{tabular}} &
        \textbf{\begin{tabular}[c]{@{}c@{}}Archetype\\detection\end{tabular}} &
        \textbf{\begin{tabular}[c]{@{}c@{}}Consistency\\checking\end{tabular}} &
        \textbf{\begin{tabular}[c]{@{}c@{}}Knowledge\\\& guidance\end{tabular}} &
        \textbf{\begin{tabular}[c]{@{}c@{}}Inter-\\operability\end{tabular}} &
        \textbf{\begin{tabular}[c]{@{}c@{}}Collab.\\support\end{tabular}} \\
        \hline
        draw.io & \xmark & \cmark & \xmark & \xmark & \xmark & \xmark & \xmark & \cmark & Partial\textsuperscript{*} \\
        \parbox[c]{2.5cm}{Visual Paradigm (Online) / Miro / Creately / EdrawMax / FigJam} &
        \xmark & \cmark & \xmark & \xmark & \xmark & \xmark & \xmark & \cmark & \cmark \\
        Kumu & \xmark & \cmark & Partial\textsuperscript{**} & \xmark & \xmark & \xmark & \xmark & \cmark & Partial\textsuperscript{*} \\
        causal-loops.com & \cmark & \cmark & Partial\textsuperscript{**} & \xmark & \xmark & \xmark & \xmark & \xmark & \xmark \\
        Loopy & \cmark & \cmark & Partial\textsuperscript{**} & \xmark & \xmark & \xmark & \xmark & Partial\textsuperscript{***} & \xmark \\
        CLD-Explorer & \cmark & \xmark & \cmark & \cmark & \xmark & \xmark & \xmark & Partial\textsuperscript{***} & \xmark \\
        LoopX & \cmark & \xmark & \cmark & \cmark & \xmark & \xmark & \xmark & \cmark & \xmark \\
        CaLMo & \cmark & \cmark & \cmark & \cmark & \cmark & \cmark & \cmark & \xmark & \xmark \\
        \hline\hline
    \end{tabular}
    
    \medskip
    \tabnote{\textsuperscript{*}Collaboration is supported via file sharing/integration or shared workspaces, but without native real-time co-editing.}
    \tabnote{\textsuperscript{**}Support for causal maps with variables and signed relationships, but without representing feedback loops as explicit modeling elements.}
    \tabnote{\textsuperscript{***}Interoperability is limited to proprietary link/file-based exchange (e.g., Loopy links and .loopy files), rather than standard exchange formats.}
\end{table*}

\section{Final Considerations}
\label{sec:conclusion}

This paper presented CaLMo, a tool to support the use of CLD in SE. Its development was motivated by the promising use of ST in SE, the need to bridge the gap between theoretical potential and practical implementation \citep {sbes_Unveiling_Julia}, and by the practical experience of some of these authors, which demonstrated the value of ST in SE and revealed the knowledge and operational challenges of using it. CaLMo was first introduced by \citet{calmo_v1}. In this paper, we evolved CaLMo, presented details about the tool requirements, compared CaLMo with other tools, and reported a study performed in a software organization to evaluate CaLMo in practice. The main evolutions made in CaLMo include: it extends the archetype-identification engine to cover the eight core archetypes, highlights each detected instance directly in the diagram (including overlapping archetypes on the same variable), offers a node-details view that links variables to the loops and archetypes they participate in, and is now available as an online, browser-accessible service.

The study results showed that, even with limited or no prior experience with ST or CLD, practitioners were able to use CaLMo to build CLDs for a real scenario and perceived the tool as useful and easy to use. In the analyzed scenario, the CLDs produced with the tool presented higher quality than those manually built. All participants reported that they would use the tool again and recommend it to other people. These initial results suggest that CaLMo has potential to support the adoption of CLD in SE, although further studies are necessary before broader conclusions can be drawn.

The current version of CaLMo still has limitations. The archetype-identification engine is based on first-order logic rules applied to the CLD structure and matches only canonical patterns (i.e., structures that replicate the basic structure of each archetype). This design decision was made to keep the identification mechanism aligned with archetype definitions commonly used in the ST literature \citep{kim1998systems}. In this sense, CaLMo intentionally focuses on ``by-the-book'' structures, making the identification process more explicit, traceable, and theoretically grounded. This design choice introduces a trade-off. While it promotes adherence to well-established archetypes, it may limit the identification of non-canonical variations, composite archetypes, or situations that depend strongly on domain-specific semantic interpretation. Therefore, CaLMo may fail to identify archetype instances and, thus, human interpretation is necessary to validate the ones detected by CaLMo, as well as identify others not detected by the tool.

Another limitation concerns delay representation, which is not addressed by CaLMo current version, limiting the representation of  situations in which the effects of one variable on the other take time to happen. Moreover, concerning CLD creation, CaLMo currently adopts a form-based workflow. Users define variables (via CRUD forms) and specify relationships between them in dedicated pages, and then CaLMo automatically generates the CLD and shows it to the user in a new page. This interaction style requires users to switch pages to see the resulting diagram and verify whether archetype instances were identified. Moreover, the form-based workflow may be less convenient for users who prefer to construct CLDs by drawing directly on the canvas. This could affect the practical adoption of CaLMo and lead some users to prefer general diagramming tools even they not providing specific features to support creating and checking CLDs.

These limitations motivated us to continue evolving CaLMo. Currently, we are working on several improvements.  To enhance visualization,  CaLMo will annotate feedback loops labels directly on the CLD canvas (e.g., \textit{R1}, \textit{B1}, \textit{B2}), avoiding the need to open the variable-details view to locate them. Regarding CLD creation, a visual editing mode is being developed, so users can add variables and relationships using graphical constructs directly on the CLD canvas, and still preserve CaLMo's underlying structured representation. This will enable a more immediate, incremental experience, with the CLD progressively rendered and archetypes dynamically detected as elements are added. New features to support interoperability and collaborative work are also being incorporated to CalMo. The tool will be able to import CLD from other tools, identify its elements, and store the CLD in the CaLMo library. Conversely, CaLMo will be able to export CLD to other tools.

In addition to these improvements, other directions for future work include extend the archetype identification engine to recognize pattern variants and to incorporate explicit delay representations. Moreover, CaLMo could be extended to support user-defined archetypes, allowing users to specify new structural patterns to be detected by the tool, thus increasing its extensibility and adaptability to domain-specific contexts. As for the tool evaluation, further studies with larger and more diverse samples, different organizational contexts, and different modeling scenarios are necessary to complement the evaluation reported in this paper.

Finally, it must be noted that, although we have proposed CaLMo to be used in the SE context, the underlying modeling primitives of CaLMo (variables, relationships, feedback loops, archetypes) are fully domain independent: no SE-specific concept is hard-coded in the model or in the detection algorithms. Therefore, the tool can be used in any context where CLDs are appropriate (e.g., organizational change, public policy, healthcare, education). Currently, we are working on the improvements mentioned above and, given that our main goal with CaLMo is to help software engineers (practitioners and researchers) build CLDs to understand systems' behaviors, identify problems and define improvement actions, to enrich the guidance currently provided by CaLMo, we are defining a set of guidelines and examples on how to build CLDs in the SE context.

\section*{Artifact Availability}
\label{sec:artifactAvailability}

The following artifacts related to CaLMo are publicly available:

\begin{itemize}
    \item \textbf{Software package.} CaLMo source code is available at \url{https://doi.org/10.5281/zenodo.18808573}.
    \item \textbf{Tool documentation.} Documentation is available at \url{https://doi.org/10.6084/m9.figshare.31290505}.
    \item \textbf{Online instance.} The tool can be accessed as a web application at \url{https://dev.nemo.inf.ufes.br/calmo/}.
    \item \textbf{Study package.} 
    The protocol, instruments, and anonymized data from the study are available at \url{https://doi.org/10.6084/m9.figshare.31290538}.
\end{itemize}

\begin{acknowledgements}
This research is supported by the Coordination for the Improvement of Higher Education Personnel - CAPES Brazil (Finance Code 001), the National Council for Scientific and Technological Development - CNPq (Process 304787/2025-6), and the Espírito Santo Research and Innovation Support Foundation - FAPES (Processes 2023-5L1FC, 2022-NGKM5, 2021-GL60J, and T.O. 1022/2022).  

We thank João Paulo A. Almeida, Felipe Frechiani de Oliveira, Rodrigo F. Calhau, and Vítor E. S. Souza for their valuable feedback during the development of this work.

We also thank the practitioners who participated in our case study for their time and valuable insights.

\end{acknowledgements}

\bibliographystyle{apalike}
\bibliography{lahass-et-al}

\end{document}